\documentclass[11pt,a4paper]{article}
\usepackage{iftex}
\ifPDFTeX\pdfoutput=1\fi
\usepackage{jheppub}
\usepackage[T1]{fontenc}
\usepackage{lmodern}
\usepackage{microtype}
\usepackage{orcidlink}
\usepackage{placeins}
\allowdisplaybreaks[1]

\newcommand{\dd}{\mathrm d}
\newcommand{\cI}{\mathcal I}
\newcommand{\cC}{\mathcal C}
\newcommand{\cZ}{\mathcal Z}
\newcommand{\Real}{\operatorname{Re}}
\newcommand{\Imag}{\operatorname{Im}}
\newcommand{\CT}{I_{\mathrm{ct}}}
\newcommand{\BH}{\mathrm{BH}}
\newcommand{\red}{\mathrm{red}}
\newcommand{\phys}{\mathrm{phys}}

\hypersetup{
    pdftitle={Complex saddles and near-extremal limits of Kerr--Newman--AdS4 black holes},
    pdfauthor={Bum-Hoon Lee, Hocheol Lee and Somyadip Thakur}}
\title{\boldmath Complex saddles and near-extremal limits of Kerr--Newman--AdS$_4$ black holes}
\author[a,b,c]{Bum-Hoon Lee\orcidlink{0009-0008-3322-2087},}
\author[d]{Hocheol Lee\orcidlink{0000-0002-4420-5898},}
\author[a]{and Somyadip Thakur\orcidlink{0000-0003-2376-5906}}

\affiliation[a]{Center for Quantum Spacetime, Sogang University,
	Seoul 04107, Republic of Korea}
\affiliation[b]{Department of Physics, Sogang University,
	Seoul 04107, Republic of Korea}
\affiliation[c]{Department of Physics, Shanghai University,
	99 Shangda Road, Baoshan District, Shanghai 200444, China}
\affiliation[d]{Department of Physics, Dongguk University,
	Seoul 04620, Republic of Korea}

\emailAdd{bhl@sogang.ac.kr}
\emailAdd{insaying@dongguk.edu}
\emailAdd{smydp3thkr@gmail.com}

\abstract{
    We investigate whether the large four-dimensional Kerr--Newman--AdS black hole still contributes to the canonical entropy integral as a complex saddle below the lower spinodal. We determine its coefficient in the contour decomposition using a flat entropy measure at fixed angular momentum and electric charge. Along a cooling path at complex inverse temperature, the small saddle overtakes the large one in exponential weight above the spinodal. Both still contribute below it until a descending flow connects them at a Stokes wall and the large saddle leaves the contour decomposition. Near coexistence, cancellation between the two saddle contributions gives Fisher zeros, and the latent heat fixes their leading imaginary spacing. Near extremality the minisuperspace action matches the static Jackiw--Teitelboim action off shell, fixing the local steepest-descent directions at the surviving small saddle. The extremal endpoint excludes zeros at sufficiently low temperature in each closed angular sector where the inverse temperature has positive real part. On this cooling path the near-extremal small black hole contributes even though its metric violates the Kontsevich--Segal--Witten bound at the AdS boundary. At slower rotation both exterior metrics remain allowable across a Stokes wall.
}


\compress

\begin{document}
\maketitle
\raggedbottom

\setlength{\abovedisplayskip}{8pt plus 3pt minus 2pt}
\setlength{\belowdisplayskip}{8pt plus 3pt minus 2pt}
\setlength{\belowdisplayshortskip}{5pt plus 2pt minus 2pt}

\section{Introduction} \label{sec:research-scope}
    At fixed angular momentum $J$ and electric charge $Q$, small and large Kerr--Newman--AdS$_4$ black holes can coexist at a first-order transition~\cite{Caldarelli:1999xj}, as in the static charged case~\cite{Chamblin:1999tk}. On cooling, the small black hole becomes dominant. The large black hole remains metastable until it meets the intermediate branch at the lower spinodal. Both branches continue below it with complex horizon parameters~\cite{Lee:2026vje}. \emph{One immediate question is how far below the lower spinodal the large black hole continues to contribute to the fixed-charge partition function as we vary the temperature.}

    To answer this question, we track the coefficient of the large black hole saddle in the contour decomposition of a reduced canonical integral. We use the outer-horizon entropy $S$ on the positive-energy branch as the integration variable. Varying $S$ at fixed $J$, $Q$ and boundary period $\beta$ defines the off-shell configurations. The conical tip~\cite{Fursaev:1995ef,Mann:1996bi} and the boundary terms appropriate to fixed $J,Q$~\cite{Caldarelli:1999xj,Hawking:1995ap} give the action $I_{\rm mini}=\beta E(S,J,Q)-S$. With a flat entropy measure the integral is
\[
    Z_{J,Q}^{\rm mini}(\beta)=\int_{S_0}^{\infty}\dd S\,
    e^{S-\beta E(S,J,Q)},\qquad \Real\beta>0 ,
\]
    where $S_0$ is the extremal entropy. In the Picard--Lefschetz decomposition, a saddle $\sigma$ contributes to the integral if its associated thimble has a nonzero coefficient
\[
    n_\sigma=\langle\mathcal C,\mathcal K_\sigma\rangle ,
\]
    where $\mathcal C=[S_0,\infty)$ is the original integration contour and $\mathcal K_\sigma$ is the upward flow manifold of the saddle $\sigma$~\cite{Witten:2010cx,Shoji:2025riv}. \emph{Our aim is to determine how this intersection number changes as the temperature is lowered through the spinodal.} The choice of contour also enters earlier minisuperspace treatments of AdS black holes~\cite{DiTucci:2020weq,Singhi:2025rfy,Ailiga:2025osa} and Lorentzian derivations of their thermal partition functions~\cite{Marolf:2022ybi,Chen:2025leq}.

    To follow the saddles through the spinodal, we cool at a fixed positive phase of $\beta$, with $T=|\beta|^{-1}$. For $(GJ,GQ)=(0.01,0.1)$ in AdS units and $\arg\beta=0.02$, the small black hole overtakes the large one in exponential weight at $T\simeq0.27671$. Both still contribute as $T$ passes the real spinodal at $0.27023$. At $T\simeq0.25985$ a descending flow from the small black hole reaches the large one. Below this Stokes wall the large black hole persists as a complex stationary point with zero intersection number.

    The small black hole approaches a finite-area extremal horizon on further cooling. Its leading low-temperature thermodynamics follows from Jackiw--Teitelboim (JT) gravity in the AdS$_2$ throat~\cite{Teitelboim:1983ux,Jackiw:1984je,Nayak:2018qej,Moitra:2019bub}. A related signature of AdS$_2$ appears in Einstein--Euler--Heisenberg--AdS black holes, where low-lying scalar damping rates track the minimum Hawking temperature as it vanishes at the extremality threshold~\cite{Hou:2026kmk}. In the near-extremal limit at fixed angular momentum and electric charge, we show that the leading correction to the extremal action $\beta E_0-S_0$ agrees with the static JT action off shell. This matching determines the local steepest-descent contours through the small black hole and the contour emanating from the extremal endpoint $S_0$. Following the flow to the large black hole requires the four-dimensional action outside the throat.

    To compare saddle selection with metric allowability, we apply the Kontsevich--Segal--Witten criterion to the reconstructed four-dimensional metrics~\cite{Kontsevich:2021dmb,Witten:2021nzp}. On the cooling path above, the near-extremal small black hole contributes even though its metric violates the bound at the AdS boundary. At $GJ=0.0003$ and the same charge, both metrics remain allowable on the chosen exterior section as the coefficient of the large black hole drops to zero.

    Near coexistence the two black hole contributions cancel at complex $\beta$, producing Fisher zeros of the entropy integral~\cite{Fischer:1965rna}, as in finite-volume first-order transitions~\cite{Lee:2008ug,Biskup_2004}. In Kerr--AdS$_5$ the analogous cancellation near the Hawking--Page transition involves thermal AdS and a large black hole~\cite{Lee:2026gcb}. Here the latent heat between the two black holes sets the leading imaginary spacing of the low-lying zeros as $G\to0$ at fixed $(GJ,GQ)$. At fixed $G>0$, the extremal endpoint controls the low-temperature integral and excludes zeros for sufficiently large $|\beta|$ in each closed angular sector inside $\Real\beta>0$.

\paragraph{Organization of the paper.}
    Sec.~\ref{sec:complex-saddles} derives the fixed-charge entropy integral and its JT limit. We follow its saddles across the Stokes wall in Sec.~\ref{sec:stokes}, test their metrics for allowability in Sec.~\ref{sec:ksw} and locate the Fisher zeros of the integral in Sec.~\ref{sec:fisher}. Sec.~\ref{sec:discussion} discusses the gravitational interpretation. Appendices~\ref{app:geometry} and~\ref{app:canonical-roots} supply the geometric derivations and numerical bounds. App.~\ref{app:grandcanonical} treats the fixed-potential ensemble. App.~\ref{sec:numerical-prescription} gives the intersection test for its saddles.

\section{Fixed-charge minisuperspace and its near-extremal limit} \label{sec:complex-saddles}
    We vary the Kerr--Newman--AdS$_4$ horizon at fixed $J$, $Q$ and boundary period $\beta$. Stationarity requires $\beta T_H=1$, where $T_H$ is the Hawking temperature. We set $\ell=1$ and $G=G_4/\ell^2$ (App.~\ref{app:geometry}).

\subsection{Horizon geometry and the near-extremal throat} \label{sec:kn-geometry}
    At fixed $J,Q$ the leading area variation normalizes the JT dilaton and, with the time rescaling, fixes the static JT action.

\subsubsection{Metric and horizon data}
    In Boyer--Lindquist coordinates the Lorentzian Kerr--Newman--AdS$_4$ metric is~\cite{Caldarelli:1999xj,Moitra:2019bub}
\begin{align}
    \dd s^2={}&-\frac{\Delta_R}{\Sigma}
    \left(\dd t-\frac{a\sin^2\theta}{\Xi}\dd\varphi\right)^2
    +\frac{\Sigma}{\Delta_R}\dd R^2+\frac{\Sigma}{\Delta_\theta}\dd\theta^2
    \nonumber\\
    &+\frac{\Delta_\theta\sin^2\theta}{\Sigma}
    \left(a\dd t-\frac{R^2+a^2}{\Xi}\dd\varphi\right)^2,
    \label{eq:kn-metric}\\
    \Sigma={}&R^2+a^2\cos^2\theta,\qquad
    \Delta_\theta=1-a^2\cos^2\theta,\qquad \Xi=1-a^2,\nonumber\\
    \Delta_R={}&(R^2+a^2)(1+R^2)-2mR+q^2.
    \label{eq:kn-metric-functions}
\end{align}
    Here $m,a,q$ are the \emph{mass, rotation and charge parameters}, with $|a|<1$, $0\le\theta\le\pi$ and $\varphi\sim\varphi+2\pi$. The outer horizon $r_+$ is the largest positive zero of $\Delta_R$. The potential vanishing at infinity is
\begin{equation}
    \mathsf A=-\frac{qR}{\Sigma}
    \left(\dd t-\frac{a\sin^2\theta}{\Xi}\dd\varphi\right).
    \label{eq:gauge}
\end{equation}
    The conserved charges and entropy are
\begin{equation}
    E=\frac{m}{G\Xi^2},\qquad J=aE,\qquad Q=\frac{q}{G\Xi},\qquad
    S=\frac{\pi(r_+^2+a^2)}{G\Xi}.
    \label{eq:geometry-charges}
\end{equation}
    With $\Delta'_R$ taken at fixed $(m,a,q)$, the horizon equation and surface gravity give
\begin{equation}
    m=\frac{(r_+^2+a^2)(1+r_+^2)+q^2}{2r_+},\qquad
    T_H=\frac{\Delta_R'(r_+)}{4\pi(r_+^2+a^2)}.
    \label{eq:geometry-horizon}
\end{equation}
    The null generator is $\chi=\partial_t+\Omega_H^{\rm BL}\partial_\varphi$. The first law $\dd E=T_H\dd S+\Omega_H\dd J+\Phi_H\dd Q$ uses $\Omega_H$ in the nonrotating frame $\varphi_{\rm nr}=\varphi+at$~\cite{Caldarelli:1999xj, Gibbons:2004ai}. The angular velocities and horizon-to-infinity potential difference are
\begin{equation}
    \Omega_H^{\mathrm{BL}}=\frac{a\Xi}{r_+^2+a^2},\qquad
    \Omega_H=\Omega_H^{\mathrm{BL}}+a
    =\frac{a(1+r_+^2)}{r_+^2+a^2},\qquad
    \Phi_H=\frac{qr_+}{r_+^2+a^2}.
    \label{eq:geometry-potentials}
\end{equation}
    \emph{In the Euclidean gauge $\mathsf A^{\rm reg}=\mathsf A+\Phi_H\dd t$, $\mathsf A^{\rm reg}(\chi)|_{r_+}=0$ on the contracting thermal circle.}

\subsubsection{Extremal horizon}
    At extremality (subscript $0$), the inner and outer horizons coincide at $r_0>0$, where $\Delta_{R,0}(r_0)=\Delta'_{R,0}(r_0)=0$. Hence
\begin{equation}
    m_0=r_0(1+a_0^2+2r_0^2),\qquad
    q_0^2=r_0^2(1+a_0^2+3r_0^2)-a_0^2.
    \label{eq:extremal-geometry}
\end{equation}
    Fix the sign of $q_0$ and impose $|a_0|<1$, $q_0^2\ge0$. The factorization
\begin{equation}
    \Delta_{R,0}=(R-r_0)^2
    \left[R^2+2r_0R+1+a_0^2+3r_0^2\right]
    \label{eq:extremal-radial-factorization}
\end{equation}
    makes $r_0$ the unique positive root. Define
\begin{equation}
    \begin{gathered}
        A_0=r_0^2+a_0^2,\qquad \Xi_0=1-a_0^2,\qquad
        V_0=\tfrac12\Delta_{R,0}''(r_0)=1+a_0^2+6r_0^2,\\
        \Sigma_0=r_0^2+a_0^2\cos^2\theta,\qquad
        \Delta_{\theta0}=1-a_0^2\cos^2\theta.
    \end{gathered}
    \label{eq:extremal-geometric-data}
\end{equation}
    These throat parameters give the double-root expansion and extremal data
\begin{equation}
    \Delta_{R,0}=V_0(R-r_0)^2+O((R-r_0)^3),\qquad
    S_0=\frac{\pi A_0}{G\Xi_0},\qquad
    \Omega_0=\frac{a_0(1+r_0^2)}{A_0},\qquad
    \Phi_0=\frac{q_0r_0}{A_0}.
    \label{eq:extremal-reference}
\end{equation}

\subsubsection{The throat at fixed charges}
    At fixed $J$ and $Q$, a small increase in $m$ shifts $\Delta_R(r_0)$ at first order in $m-m_0$. Since the extremal zero at $R=r_0$ is quadratic in $R-r_0$, the horizons separate as $\sqrt{m-m_0}$. We set $m=m_0+\epsilon^2\mathfrak m$ with $\mathfrak m>0$ fixed as $\epsilon\to0^+$. By~\eqref{eq:geometry-charges} the charge constraints are
\begin{equation}
    \frac{ma}{(1-a^2)^2}=\frac{m_0a_0}{\Xi_0^2},\qquad
    \frac{q}{1-a^2}=\frac{q_0}{\Xi_0}.
    \label{eq:exact-fixed-charge-family}
\end{equation}
    Since $a/(1-a^2)^2$ has derivative $(1+3a^2)/(1-a^2)^3>0$ for $|a|<1$, the real branch through $(a_0,q_0)$ is unique. It expands as~\cite{Moitra:2019bub}
\begin{equation}
    \begin{aligned}
        m&=m_0+\epsilon^2\mathfrak m,\\
        a&=a_0\left[1-\epsilon^2
        \frac{\Xi_0\mathfrak m}{m_0(1+3a_0^2)}\right]+O(\epsilon^4),\\
        q&=q_0\left[1+\epsilon^2
        \frac{2a_0^2\mathfrak m}{m_0(1+3a_0^2)}\right]+O(\epsilon^4).
    \end{aligned}
    \label{eq:fixed-charge-geometric-scaling}
\end{equation}
    Including the variation of $\Xi$ in $E=m/(G\Xi^2)$ gives the excitation above $E_0=m_0/(G\Xi_0^2)$,
\begin{equation}
    E-E_0=\frac{\epsilon^2\mathfrak m}
    {G\Xi_0(1+3a_0^2)}+O(\epsilon^4/G).
    \label{eq:geometric-excitation-energy}
\end{equation}
    Balancing $\Delta_R(r_0)=-2\epsilon^2 A_0\mathfrak m/[r_0(1+3a_0^2)]+O(\epsilon^4)$ against $V_0(R-r_0)^2$ gives the order-$\epsilon$ splitting, with $\rho_h>0$,
\begin{equation}
    \rho_h^2=\frac{2A_0\mathfrak m}{r_0(1+3a_0^2)V_0},\qquad
    r_\pm=r_0\pm\epsilon\rho_h+O(\epsilon^2).
    \label{eq:horizon-splitting}
\end{equation}
    For bounded $\rho$ at fixed extremal data, $R=r_0+\epsilon\rho$ gives
\begin{equation}
    \Delta_R(r_0+\epsilon\rho)
    =\epsilon^2V_0(\rho^2-\rho_h^2)+O(\epsilon^3).
    \label{eq:near-extremal-delta}
\end{equation}
    In coordinates corotating with the extremal horizon,
\begin{equation}
    R=r_0+\epsilon\rho,\qquad
    t=\frac{A_0}{\epsilon V_0}\widehat t,\qquad
    \varphi=\widehat\varphi+\frac{a_0\Xi_0}{A_0}t.
    \label{eq:near-horizon-scaling}
\end{equation}
    The rotational connection comes from the term linear in $R-r_0$ in the second angular one-form. With $k=2a_0r_0\Xi_0/(V_0A_0)$, App.~\ref{app:oneforms} gives
\begin{equation}
    \begin{aligned}
        \dd s^2_{\mathrm{NH}}={}&\frac{\Sigma_0}{V_0}
        \left[-f(\rho)\dd\widehat t^2+\frac{\dd\rho^2}{f(\rho)}\right]
        +\frac{\Sigma_0}{\Delta_{\theta0}}\dd\theta^2\\
        &+\frac{\Delta_{\theta0}\sin^2\theta\,A_0^2}{\Sigma_0\Xi_0^2}
        \left(\dd\widehat\varphi+k\rho\dd\widehat t\right)^2,
        \qquad f(\rho)=\rho^2-\rho_h^2.
    \end{aligned}
    \label{eq:near-horizon-metric}
\end{equation}
    Component errors are $O(\epsilon)$ on compact exterior patches $\rho>\rho_h$. The pole at $f=0$ is a coordinate singularity, and $\rho_h\to0$ recovers the extremal throat~\cite{Kunduri:2008tk}. For smooth solutions $\beta=\beta_H=T_H^{-1}$. Eqs~\eqref{eq:geometry-horizon}~and~\eqref{eq:near-horizon-scaling} fix the throat temperature $\widehat T$,
\begin{equation}
    T_H=\frac{\epsilon V_0\rho_h}{2\pi A_0}+O(\epsilon^2),\qquad
    \widehat T=\frac{\rho_h}{2\pi},\qquad
    \widehat\beta=\frac{\epsilon V_0}{A_0}\beta
    \longrightarrow\frac{2\pi}{\rho_h}.
    \label{eq:throat-thermal-normalization}
\end{equation}
    The expansion $\Omega_H^{\rm BL}=a_0\Xi_0/A_0-2\epsilon a_0r_0\Xi_0\rho_h/A_0^2+O(\epsilon^2)$ gives the throat generator $\widehat\chi=\partial_{\widehat t}-k\rho_h\partial_{\widehat\varphi}$. Along its orbits $\psi=\widehat\varphi+k\rho_h\widehat t$ is constant. At $\widehat t=-i\widehat\tau$ we thus identify
\begin{equation}
    (\widehat\tau,\widehat\varphi)\sim
    (\widehat\tau+\widehat\beta,
    \widehat\varphi+i k\rho_h\widehat\beta).
    \label{eq:throat-euclidean-identification}
\end{equation}
    At fixed $\psi$ the disk closes smoothly for $\widehat\beta=2\pi/\rho_h$. The fibre form $\dd\psi-ik(\rho-\rho_h)\dd\widehat\tau$ is regular at the tip but makes the Euclidean metric complex for real nonzero $a_0$. The shift by $\Phi_H$ makes $\mathsf A^{\rm reg}$ vanish along the contracting circle (App.~\ref{app:oneforms}).

\subsubsection{The AdS$_2$ base and the area dilaton}
    The extremal horizon cross-section has topology $S^2$. Rotation fibres the azimuthal circle over the AdS$_2$ base. For the two-dimensional action we normalize the black hole base of~\eqref{eq:near-horizon-metric} by
\begin{equation}
    \dd s_2^2=L_2^2\left[-f(\rho)\dd\widehat t^2
    +\frac{\dd\rho^2}{f(\rho)}\right],\qquad
    L_2^2=\frac{A_0}{V_0},\qquad \mathcal R_2=-\frac{2}{L_2^2}.
    \label{eq:ads2-base}
\end{equation}
    For $a_0=0$ the four-dimensional warp factor $\Sigma_0/A_0$ equals unity and the rotational connection vanishes. The throat is locally AdS$_2\times S^2$ with $L_2^2=r_0^2/(1+6r_0^2)$ and sphere radius $r_0$. At fixed $(t,R)$, expand the angular area variable $X=\mathcal A/(4\pi)$ about $X_0$ before taking the throat limit (App.~\ref{app:area-dilaton}),
\begin{equation}
    X=X_0+\epsilon\frac{2r_0\rho}{\Xi_0}+O(\epsilon^2),\qquad
    X_0=\frac{A_0}{\Xi_0},\qquad S_0=\frac{\pi X_0}{G}.
    \label{eq:throat-area-dilaton}
\end{equation}
    For bounded $\rho$, $\Delta_R$ enters the area at $O(\epsilon^2)$. The linear variation $X-X_0$ is the fixed-charge JT dilaton~\cite{Moitra:2019bub}. At the outer horizon $X=(r_+^2+a^2)/\Xi$ and $S = \pi X / G$, so~\eqref{eq:throat-thermal-normalization} gives
\begin{equation}
    \left.\left(\frac{\partial S}{\partial T_H}\right)_{J,Q} \right|_{T_H=0^+} = \frac{4\pi^2 r_0 A_0}{G\Xi_0 V_0}.
\end{equation}
    With the first law $\dd E=T_H\dd S$, this slope reproduces the quadratic excitation energy~\eqref{eq:geometric-excitation-energy}.

\subsection{The four-dimensional canonical action} \label{sec:minisuperspace}
    At fixed $(J,Q)$ the trial horizon $r=r_+$ determines the smooth period $\beta_H$ independently of $\beta$. For $\beta\ne\beta_H$ the conical curvature contributes to the action. With bulk radius $R$, set
\begin{equation}
    \begin{gathered}
        \Xi=1-a^2,\qquad A=r^2+a^2,\qquad D=A(1+r^2)+q^2,\\
        N=r^2(1+a^2+3r^2)-a^2-q^2.
    \end{gathered}
    \label{eq:abbreviations}
\end{equation}
    The horizon equation and surface gravity give
\begin{equation}
    E=\frac{D}{2Gr\Xi^2},\qquad T_H=\frac{N}{4\pi rA},
    \label{eq:thermo-input}
\end{equation}
    with charges and potentials as in~\eqref{eq:geometry-charges}~and~\eqref{eq:geometry-potentials}. The Euclidean Dirichlet action is~\cite{Gibbons:1976ue,Caldarelli:1999xj}
\begin{equation}
    \begin{aligned}
        I_4^D={}&-\frac1{16\pi G}\int_{\mathcal M}\dd^4x\sqrt g\,
        (\mathcal R_4+6-F_{\mu\nu}F^{\mu\nu})\\
        &-\frac1{8\pi G}\int_{\partial\mathcal M}\dd^3x\sqrt h\,K+I_{\mathrm{ct}}.
    \end{aligned}
    \label{eq:four-dimensional-dirichlet}
\end{equation}
    We use the outward normal for $K$ and the counterterms of App.~\ref{app:geometry}. At $t=-i\tau$ real Lorentzian charges give an imaginary electric potential. For a common boundary frame, rescale the induced Lorentzian metric by $R^{-2}$, set $\varphi_{\rm nr}=\varphi+at$, $\tan\Theta=\tan\theta/\sqrt\Xi$ and rescale by $\Xi/\Delta_\theta$. The static boundary has round unit spheres, $0\le\Theta\le\pi$. In this frame the smooth action is
\begin{equation}
    I_4^{D,\mathrm{smooth}}
    =\beta_H(E-\Omega_HJ-\Phi_HQ)-S,\qquad \beta_H=T_H^{-1}.
    \label{eq:smooth-quantum-statistical}
\end{equation}
    App.~\ref{app:smooth-action-check} evaluates the bulk and boundary terms. A Legendre transform fixes total $J$ and $Q$.

\subsubsection{Boundary terms and conical curvature} \label{sec:canonical-cone}
    The on-shell Maxwell variation of~\eqref{eq:four-dimensional-dirichlet} leaves $\sqrt h\,n_\mu F^{\mu\nu}\delta\mathsf A_\nu/(4\pi G)$ at the boundary. Fixed flux requires the boundary term~\cite{Hawking:1995ap}
\begin{equation}
    I_{\mathrm{flux}}=-\frac1{4\pi G}\int_{\partial\mathcal M}
    \dd^3x\sqrt h\,n_\mu F^{\mu\nu}\mathsf A_\nu.
    \label{eq:canonical-maxwell-boundary}
\end{equation}
    At infinity $\mathsf A_\tau=-i\Phi_H$ and $\int_{S^2}\dd^2x\,\sqrt h\,n_\mu F^{\mu\tau}=-4\pi iGQ$, so~\eqref{eq:canonical-maxwell-boundary} gives $+\beta\Phi_HQ$. The rigid thermal twist is conjugate to $J$. At fixed $\beta_H$ the first law gives $\delta I_4^{D,\mathrm{smooth}}=-\beta_H(J\,\delta\Omega_H+Q\,\delta\Phi_H)$. Adding $\beta_H(\Omega_HJ+\Phi_HQ)$ thus yields $\beta_HE-S$~\cite{Caldarelli:1999xj}. Fixing local charge densities would further constrain their fluctuations. Following Ref.~\cite{Li:2022oup}, we vary the cone angle. At a rotating nonextremal outer horizon the thermal identification fixes $\psi=\varphi+i\Omega_H^{\rm BL}\tau$ for any real $\beta>0$,
\begin{equation}
    (\tau,\varphi)\sim(\tau+\beta,\varphi-i\beta\Omega_H^{\rm BL}).
    \label{eq:canonical-bolt-twist}
\end{equation}
    Thus $\Delta\varphi_{\rm nr}=-i\beta\Omega_H$ at infinity. The horizon potentials vary at fixed charges. On each stationary exterior the regular bulk and asymptotic terms scale with $\alpha=\beta/\beta_H$,
\begin{equation}
    I_{\mathrm{ext}}^D=\alpha I_4^{D,\mathrm{smooth}}
    =\beta(E-\Omega_HJ-\Phi_HQ)-\alpha S.
    \label{eq:canonical-exterior-action}
\end{equation}
    At fixed bolt angles the leading normal metric is $\dd s_\perp^2+\kappa_H^2s_\perp^2\dd\tau^2$, with proper distance $s_\perp$ and $\kappa_H=2\pi T_H$. Since the corotating time--angle term and $\mathsf A_\tau^{\rm reg}$ vanish as $O(s_\perp^2)$, only the normal cone contributes singular curvature~\cite{Fursaev:1995ef, Mann:1996bi},
\begin{equation}
    \int\dd^4x\sqrt g\,\mathcal R_{4,\mathrm{sing}}
    =4\pi(1-\alpha)\mathcal A_H,\qquad
    I_{\mathrm{tip}}=-(1-\alpha)S,\qquad \mathcal A_H=4GS.
    \label{eq:four-dimensional-conical-tip}
\end{equation}
    Combining the exterior, tip and canonical boundary terms gives
\begin{equation}
    \begin{aligned}
        I_{4,J,Q}^{\mathrm{mini}}(r;\beta)
        &=I_{\mathrm{ext}}^D+I_{\mathrm{tip}}
        +\beta\Omega_HJ+\beta\Phi_HQ\\
        &=\beta E(r,J,Q)-S(r,J,Q).
    \end{aligned}
    \label{eq:canonical-conical-action}
\end{equation}
    The tip restores the full entropy and the Legendre transforms cancel the potential terms. In the original parameters,
\begin{equation}
    \begin{gathered}
        I_{4,J,Q}^{\mathrm{mini}}
        =\frac{\beta[(r^2+a^2)(1+r^2)+q^2]}{2Gr\Xi^2}
        -\frac{\pi(r^2+a^2)}{G\Xi},\\
        aE=J,\quad \frac{q}{G\Xi}=Q.
    \end{gathered}
    \label{eq:canonical-action-parameters}
\end{equation}
    The constraints fix $a(r),q(r)$. By the first law, $\partial_r I_{4,J,Q}^{\mathrm{mini}}=(\beta T_H-1)\partial_r S$. Thus interior saddles with $\partial_r S\ne0$ have the smooth period $\beta_H$. We take $\beta E_0-S_0$ as the nonextremal disk limit and continue the action to complex $\beta$. At extremality the Euclidean topology changes and the horizon recedes to infinite proper distance~\cite{Carroll:2009maa}.

\subsubsection{The entropy contour} \label{sec:canonical-model}
    Set $u=GS/\pi$, $j=GJ$, $e=GQ$, $w=GE$ and $p(u)=u(1+u)+e^2$. Then $A=u\Xi$, $1+r^2=(1+u)\Xi$, $q=e\Xi$ and $w=p/(2r)$. Eliminating $r,a$ via $r^2=u-(1+u)a^2$ and $a=j/w$ gives
\begin{equation}
    4uw^2=p(u)^2+4(1+u)j^2.
    \label{eq:canonical-dimensionless-mass}
\end{equation}
    In physical variables~\cite{Caldarelli:1999xj},
\begin{equation}
    H(S;J,Q):=E^2=
    \frac{S}{4\pi G}\left[
    \left(1+\frac{\pi GQ^2}{S}+\frac{GS}{\pi}\right)^2
    +\frac{4\pi^2J^2}{S^2}\left(1+\frac{GS}{\pi}\right)\right].
    \label{eq:canonical-mass}
\end{equation}
    For $u>0$ the positive-energy branch $w>0$ gives
\begin{equation}
    a=\frac{j}{w},\qquad r=\frac{p(u)}{2w},\qquad
    q=e\Xi,\qquad m=w\Xi^2 .
    \label{eq:canonical-inverse-map}
\end{equation}
    Since $4u(w^2-j^2)=p^2+4j^2>0$, we have $|a|<1$, $r>0$ and $\Delta_R(r)=0$. At fixed $(j,e)$ primes on $w$ and $h=w^2$ denote $u$ derivatives. The mass relation gives $2u w'=r(1+2u)-w\Xi$, hence $\Delta_R'(r)=2\Xi[r(1+2u)-w\Xi]=4A w'$. The signed temperature $w'/\pi=\partial_S E$ distinguishes the horizons since
\begin{equation}
    h''(u)=\frac14\left(6u+4+\frac{2(e^4+4j^2)}{u^3}\right)>0.
    \label{eq:canonical-mass-convexity}
\end{equation}
    For $(j,e)\ne(0,0)$, $h'$ changes sign only at the extremal coordinate $u_0$, where $\Delta_R$ has a double radial root. By convexity of $\Delta_R$ for $R>0$, $u>u_0$ gives outer horizons and $u<u_0$ inner horizons. On $u\ge u_0$, $\dd(r^2)/\dd u=\Xi+2(1+u)j^2w'/w^3>0$ makes $u$ a one-to-one coordinate. Schwarzschild--AdS ($j=e=0$) has no finite-area extremal endpoint.

    With $S_0=\pi u_0/G$ and $I_{4,J,Q}^{\mathrm{mini}}=\beta\sqrt H-S$, the outer-horizon integral is
\begin{equation}
    Z_{J,Q}^{\mathrm{mini}}(\beta)
    =\int_{S_0}^{\infty}\dd S\;\mu(S;J,Q)
    e^{S-\beta\sqrt{H(S;J,Q)}}.
    \label{eq:canonical-entropy-integral}
\end{equation}
    For $\Real\beta>0$, $E\sim\sqrt G S^{3/2}/(2\pi^{3/2})$ ensures convergence for $\mu$ locally integrable at $S_0$ and at most polynomial at infinity. The action leaves $\mu$ undetermined. For the thimble decomposition and Fisher zeros we take the flat measure $\mu=1$, orient the contour towards increasing $S$ and specify the side of approach at Stokes walls.

\subsection{Matching to static JT gravity} \label{sec:near-extremal}
    With dilaton~\eqref{eq:throat-area-dilaton} and throat time~\eqref{eq:near-horizon-scaling}, we compare~\eqref{eq:canonical-conical-action} with the static JT action~\cite{Moitra:2019bub} off shell at the same trial horizon and boundary period.

\subsubsection{Expansion at fixed charges} \label{sec:canonical-near-action}
    Set $x=r-r_0$, with primes now denoting $r$ derivatives at fixed $J,Q$. The first law gives $E'_0=T_H(r_0)S'_0=0$, so $J=aE$ and $q=GQ\Xi$ imply $a'_0=q'_0=0$. Hence
\begin{equation}
    S'_0=\frac{2\pi r_0}{G\Xi_0},\qquad
    T'_0=\frac{V_0}{2\pi A_0},\qquad
    E''_0=T'_0S'_0=\frac{r_0V_0}{G\Xi_0A_0}.
    \label{eq:canonical-derivatives}
\end{equation}
    Inserting $a''_0=-a_0E''_0/E_0$ into $S=\pi(r^2+a^2)/(G\Xi)$ gives the fixed-period entropy correction,
\begin{equation}
    S''_0=\frac{2\pi}{G\Xi_0} \left(1-\frac{a_0^2(1+r_0^2)V_0}{A_0(1+a_0^2+2r_0^2)}\right).
\end{equation}
    At fixed extremal geometry,
\begin{align}
    E-E_0&=\tfrac12 E''_0 x^2+O(x^3/G),\nonumber\\
    S-S_0&=S'_0x+\tfrac12 S''_0x^2+O(x^3/G),
    \label{eq:canonical-energy-entropy-expansion}\\
    I_{4,J,Q}^{\mathrm{mini}}-(\beta E_0-S_0)
    &=-S'_0x+\tfrac12(\beta E''_0-S''_0)x^2
    +O\!\left((1+|\beta|)|x|^3/G\right).
    \label{eq:canonical-near-extremal-offshell}
\end{align}
    Both $E''_0$ and $S''_0$ enter the fixed-period quadratic term. For $x=O(\epsilon)$, $\beta=O(\epsilon^{-1})$, the throat scaling makes $\beta E''_0x^2/2$ and $-S'_0x$ both $O(\epsilon/G)$, but the quadratic entropy term is $O(\epsilon^2/G)$.

\subsubsection{The action in throat time} \label{sec:scaled-throat-action}
    Let $\rho_+$ and $\rho$ denote the trial horizon and bulk radius in~\eqref{eq:near-horizon-scaling}. At fixed $\widehat\beta$ set
\begin{equation}
    x=\epsilon\rho_+,\qquad
    \beta=\frac{A_0}{\epsilon V_0}\widehat\beta,\qquad
    \widehat C=\frac{\epsilon r_0}{G\Xi_0}.
    \label{eq:action-throat-scaling}
\end{equation}
    For bounded $\rho_+,\widehat\beta$,
\begin{equation}
    \begin{aligned}
        I_{4,J,Q}^{\mathrm{mini}}
        &=\beta E_0-S_0+I_{\mathrm{JT,dyn}}^{\mathrm{mini}}(\rho_+;\widehat\beta)+O(\epsilon^2/G),\\
        I_{\mathrm{JT,dyn}}^{\mathrm{mini}}
        &=\widehat C\left(\frac{\widehat\beta\rho_+^2}{2}-2\pi\rho_+\right).
    \end{aligned}
    \label{eq:offshell-action-matching}
\end{equation}
    Subtracting the extremal action gives
\begin{equation}
    \begin{aligned}
        \Delta I_\epsilon(\rho_+;\widehat\beta)
        &:=
        I_{4,J,Q}^{\mathrm{mini}}
        \left(r_0+\epsilon\rho_+;
        \frac{A_0\widehat\beta}{\epsilon V_0}\right)
        -\beta E_0+S_0,\\
        \lim_{\epsilon\to0}
        \frac{\Delta I_\epsilon}{\widehat C}
        &=\frac{\widehat\beta\rho_+^2}{2}-2\pi\rho_+ .
    \end{aligned}
    \label{eq:normalized-ads4-jt-limit}
\end{equation}
    On this branch the normalized error is $O(\epsilon)$ uniformly for bounded $(\rho_+,\widehat\beta)$. Restoring the disk entropy gives
\begin{equation}
    \begin{aligned}
        I_{\mathrm{JT}}^{\mathrm{mini}}
        &=-S_0+\widehat C
        \left(\frac{\widehat\beta\rho_+^2}{2}-2\pi\rho_+\right),\\
        I_{4,J,Q}^{\mathrm{mini}}
        &=\beta E_0+I_{\mathrm{JT}}^{\mathrm{mini}}
        +O(\epsilon^2/G).
    \end{aligned}
    \label{eq:total-ads4-jt-action}
\end{equation}
    The exterior supplies $\beta E_0$ and the JT disk the topological term $-S_0$. Sec.~\ref{sec:jt-conical-derivation} evaluates the dynamical term. In throat time,
\begin{equation}
    \begin{gathered}
        \widehat E=\frac{A_0}{\epsilon V_0}(E-E_0)
        =\frac{\widehat C}{2}\rho_+^2+O(\epsilon^2/G),\\
        S-S_0=2\pi\widehat C\rho_++O(\epsilon^2/G).
    \end{gathered}
    \label{eq:throat-energy-entropy}
\end{equation}
    Varying the leading action $\widehat\beta\widehat E-(S-S_0)$ at fixed charges gives
\begin{equation}
    \partial_{\rho_+}I_{\mathrm{JT,dyn}}^{\mathrm{mini}}
    =\widehat C(\widehat\beta\rho_+-2\pi)=0,\qquad
    \rho_{+,*}=\frac{2\pi}{\widehat\beta}.
    \label{eq:throat-mini-saddle}
\end{equation}
    This gives the smoothness condition~\eqref{eq:throat-thermal-normalization} and stationary dynamical action $-2\pi^2\widehat C/\widehat\beta$. In asymptotic time,
\begin{equation}
    \begin{gathered}
        I_{4,J,Q}^{\mathrm{on}}=\beta E_0-S_0
        -\frac{2\pi^2C_{J,Q}}{\beta}+O(G^{-1}\beta^{-2}),\\
        C_{J,Q}=\frac{r_0A_0}{G\Xi_0V_0},\qquad
        \widehat C=\frac{\epsilon V_0}{A_0}C_{J,Q}.
    \end{gathered}
    \label{eq:canonical-coefficient}
\end{equation}
    The coefficient agrees with Ref.~\cite{Moitra:2019bub}. For RN--AdS$_4$, $C_Q=r_0^3/[G(1+6r_0^2)]=r_0L_2^2/G$.

\subsubsection{JT boundary and tip terms} \label{sec:jt-conical-derivation}
    Following Sec.~5 and App.~D of Ref.~\cite{Moitra:2019bub}, we add canonical boundary terms and eliminate the electric and rotational gauge fields at fixed flux. Expanding $-(4G)^{-1}\int\sqrt{g_2}\,X\mathcal R_2$ about $X_0=A_0/\Xi_0$ to first order in $Y=X-X_0$ gives
\begin{align}
    I_{\mathrm{JT}}&=-S_0\chi(\mathcal M_2)+I_{\mathrm{JT,dyn}}
    +\text{higher-order terms},
    \nonumber\\
    I_{\mathrm{JT,dyn}}&=
    -\frac1{4G}\int_{\mathcal M_2}\dd^2x\sqrt{g_2}\,
    Y\left(\mathcal R_2+\frac2{L_2^2}\right)\nonumber\\
    &\quad-\frac1{2G}\int_{\partial\mathcal M_2}\dd v\sqrt h\,
    Y\left(K-\frac1{L_2}\right).
    \label{eq:jt-canonical-action}
\end{align}
    At fixed flux the extremal equations $U(X_0)=0$, $U'(X_0)=2/L_2^2$ fix the linear potential. Exterior matching fixes the subtraction $K-1/L_2$~\cite{Moitra:2019bub}. The constant curvature coupling gives
\begin{equation}
    -\frac{X_0}{4G}\left(\int\sqrt{g_2}\,\mathcal R_2
    +2\int\sqrt h\,K\right)
    =-\frac{\pi X_0}{G}\chi(\mathcal M_2)=-S_0\chi(\mathcal M_2),
    \label{eq:jt-topological-action}
\end{equation}
    including the conical tip. The disk has $\chi(\mathcal M_2)=1$ and the exterior contributes $\beta E_0$. For the dynamical term take
\begin{equation}
    \begin{gathered}
        \dd s_2^2=L_2^2\left[f(\rho)\dd\widehat\tau^2
        +\frac{\dd\rho^2}{f(\rho)}\right],\qquad
        f(\rho)=\rho^2-\rho_+^2,\quad
        \\
        Y=2G\widehat C\rho,\qquad
        \widehat\tau\sim\widehat\tau+\widehat\beta.
    \end{gathered}
    \label{eq:jt-mini-family}
\end{equation}
    The uplift retains the rotational fibre and identification~\eqref{eq:throat-euclidean-identification} with $\rho_h$ replaced by $\rho_+$. The regular bulk term vanishes since $\mathcal{R}_2=-2/L_2^2$. The tip is smooth for $\widehat\beta\rho_+=2\pi$. At a cutoff $\rho_c$,
\begin{equation}
    \begin{gathered}
        \sqrt h=L_2\sqrt{f_c},\qquad
        K=\frac{\rho_c}{L_2\sqrt{f_c}},\\
        I_{\mathrm{outer}}=-\widehat\beta\widehat C\rho_c
        (\rho_c-\sqrt{\rho_c^2-\rho_+^2})
        \longrightarrow-\frac{\widehat C\widehat\beta\rho_+^2}{2}.
    \end{gathered}
    \label{eq:jt-outer-boundary}
\end{equation}
    In the overlap $\rho_+,1\ll\rho_c$, $\epsilon\rho_c\ll\min(r_0,1)$, varying $\rho_+$ changes the proper period $\widehat\beta L_2\sqrt{\rho_c^2-\rho_+^2}$ by a relative $O(\rho_+^2/\rho_c^2)$, leaving its leading renormalized value unchanged.

    For a deficit $\delta=2\pi-\widehat\beta\rho_+$, $\int\sqrt{g_2}\,\mathcal{R}_{2,\mathrm{sing}}=2\delta$ gives
\begin{equation}
    I_{\mathrm{tip}}^{\mathrm{JT}}=-\frac{Y_+}{2G}\delta
    =-\widehat C\rho_+(2\pi-\widehat\beta\rho_+).
    \label{eq:jt-conical-tip}
\end{equation}
    Together these terms give
\begin{equation}
    I_{\mathrm{outer}}+I_{\mathrm{tip}}^{\mathrm{JT}}
    =\widehat C\left(\frac{\widehat\beta\rho_+^2}{2}-2\pi\rho_+\right)
    =I_{\mathrm{JT,dyn}}^{\mathrm{mini}}.
    \label{eq:jt-mini-action-equality}
\end{equation}
    This reproduces the dynamical term in~\eqref{eq:total-ads4-jt-action} for every trial horizon.

\subsection{The throat integral and the extremal endpoint} \label{sec:strict-extremal-jt}
    At fixed $G$ and bounded $\rho_+,\widehat\beta$, the dynamical term is $O(\epsilon/G)$ with error $O(\epsilon^2/G)$. Thus
\begin{equation}
    I_{4,J,Q}^{\mathrm{mini}}-\beta E_0\longrightarrow -S_0 .
    \label{eq:strict-extremal-disk-action}
\end{equation}
    Dividing by the dilaton coefficient retains the correction~\eqref{eq:normalized-ads4-jt-limit}. For $G=\epsilon g_*$, $g_*>0$, at fixed extremal geometry the dynamical term remains finite, with $\widehat C=r_0/(g_*\Xi_0)$ and action error $O(\epsilon)$. We fix $(GJ,GQ)$ in the limit and $(J,Q)$ within each thermal family.

\subsubsection{The induced measure} \label{sec:throat-mini-integral}
    Changing variables gives
\begin{equation}
    S-S_0=2\pi\widehat C\rho_++O(\epsilon^2/G),\qquad
    \dd S=\left[2\pi\widehat C+O(\epsilon^2/G)\right]\dd\rho_+.
    \label{eq:throat-measure-jacobian}
\end{equation}
    Locally, \eqref{eq:canonical-entropy-integral} becomes
\begin{equation}
    \begin{gathered}
        Z_{J,Q}^{\mathrm{loc}}\simeq e^{S_0-\beta E_0}
        \int_{\mathcal C_{\mathrm{NH}}^{(\Lambda)}}\dd\rho_+\,
        \widehat\mu(\rho_+)
        \exp\!\left[\widehat C
        \left(2\pi\rho_+-\frac{\widehat\beta\rho_+^2}{2}\right)\right],\\
        \widehat\mu\,\dd\rho_+=\mu\,\dd S.
    \end{gathered}
    \label{eq:throat-minisuperspace-integral}
\end{equation}
    The segment $0\le\rho_+\le\Lambda$ inherits the entropy contour's orientation and lateral prescription. The throat expansion requires $\epsilon\Lambda\ll\min(r_0,1)$, and exponentiation further requires $O[\epsilon^2(\Lambda^2+|\widehat\beta|\Lambda^3)/G]\ll1$. Sec.~\ref{sec:jt-thimble-limit} identifies the ends of the full cycle. In asymptotic time the Schwarzian action for boundary reparametrizations is~\cite{Maldacena:2016upp}
\begin{equation}
    I_{\mathrm{IR}}[f]=\beta E_0-S_0
    -C_{J,Q}\int_0^\beta\dd v\;
    \left\{\tan\frac{\pi f(v)}\beta,v\right\}+\cdots,
    \qquad f(v+\beta)=f(v)+\beta.
    \label{eq:matched-schwarzian}
\end{equation}
    Here $\{F,v\}=F'''/F'-\tfrac32(F''/F')^2$. The thermal solution $f(v)=v$ reproduces $-2\pi^2C_{J,Q}/\beta$ in~\eqref{eq:canonical-coefficient}. Gauge fields also enter the nonrotating charged quantum partition function~\cite{Iliesiu:2020qvm}. The rotating quantum measure requires separate matching.

\subsubsection{The endpoint crossover} \label{sec:endpoint-benchmark}
    Set $y=S-S_0\ge0$ and $C=C_{J,Q}>0$.\footnote{For the charges $(GJ,GQ)=(0.01,0.1)$ used in Sec.~\ref{sec:stokes}, Eq.~\eqref{eq:canonical-coefficient} gives $GC\simeq0.00238325741$.} Since $\partial_SE|_0=0$ and $\partial_S^2E|_0=1/(4\pi^2C)$,
\begin{equation}
    E=E_0+\frac{y^2}{8\pi^2C}+O(y^3),\qquad
    I=\beta E_0-S_0+\frac{\beta y^2}{8\pi^2C}-y+O(\beta y^3).
    \label{eq:endpoint-action}
\end{equation}
    For $T=1/\beta>0$ the quadratic saddle $y_*=4\pi^2CT$ has width $\sigma_y=2\pi\sqrt{CT}$. Replacing a smooth nonvanishing measure by its endpoint value $\mu_0$, we integrate the Gaussian over $y\ge0$ to obtain
\begin{equation}
    \begin{gathered}
        Z_{\mathrm{quad}}=
        \mu_0e^{S_0-\beta E_0}
        \sqrt{\frac{2\pi^3C}{\beta}}\,
        e^{\lambda}\operatorname{erfc}(-\sqrt\lambda),\\
        \lambda=2\pi^2CT.
    \end{gathered}
    \label{eq:endpoint-erfc}
\end{equation}
    The endpoint lies $y_*/\sigma_y=2\pi\sqrt{CT}$ widths from the saddle. The half-line to full-line ratio $\tfrac12\operatorname{erfc}(-\sqrt\lambda)$ approaches one for $CT\gg1$ and one half as $CT\to0$. For real $\beta>0$ the quadratic upward flow crosses the half-line once. The chain from $y=0$ supplies the correction. For $\Real\beta>0$ take $\lambda=2\pi^2C/\beta$ and the principal square roots. Using~\eqref{eq:endpoint-erfc} in~\eqref{eq:canonical-entropy-integral} requires a slowly varying measure and small absolute errors in the exponent. At fixed $(j,e)$, $C=O(G^{-1})$ and $\partial_S^3E|_0=O(G^2)$. For $CT\gg1$ the cubic term in $\beta E$ at $y_*$ is generically $O(T^2/G)$, falling to $O(G)$ across a Gaussian width in the crossover $T=O(G)$. At fixed $G$ and real $\widehat\beta$, the width in $\rho_+$ grows as $\sqrt{G/\epsilon}$, so extending \eqref{eq:throat-minisuperspace-integral} to infinity requires control beyond bounded $\rho_+$. By the first law, $\mu(S)\dd S=[\mu(S(E))/T_H]\dd E$. For $\mu(S_0)\ne0$ the energy density has an integrable $(E-E_0)^{-1/2}$ singularity. A flat $\dd E$ measure gives entropy density $T_H$, which vanishes at $S_0$ and changes the crossover. The corotating thermal circle contracts at a smooth nonextremal horizon, giving the Euclidean time--radial disk that defines $\beta E_0-S_0$ in the limit. At exact extremality the horizon is infinitely distant. With periodic Euclidean time the circle is noncontractible and the exterior has topology $S^1 \times \mathbb{R} \times S^2$~\cite{Hawking:1994ii, Carroll:2009maa}.

\section{Canonical saddles, Stokes jumps and the JT limit} \label{sec:stokes}
    We cool along $\beta=e^{i\delta}/T$ at fixed charges and phase $0<|\delta|<\pi/2$. Two saddles approach $S_0$ on opposite energy sheets. Upward crossings of the entropy contour determine which contributes.

\subsection{Complex saddles and their JT limit}
    We first identify the complex saddles of the fixed-charge action. Two saddles approach the extremal entropy $S_0$ on opposite energy sheets. We show how the saddle on the positive-energy sheet reduces to the static JT black hole in the near-extremal limit.

\subsubsection{Critical points on the energy surface}
    For the exponent $\cI=S-\beta E=-I_{4,J,Q}^{\mathrm{mini}}$ in~\eqref{eq:canonical-entropy-integral}, the continued saddle condition $\beta\,\partial_SE=1$ in a regular entropy chart with $E\ne0$ reads
\begin{equation}
    \beta H'(S_\sigma)=2E_\sigma,\qquad E_\sigma^2=H(S_\sigma).
    \label{eq:canonical-saddle-unsquared}
\end{equation}
    In the variables of Sec.~\ref{sec:canonical-model},
\begin{equation}
    \begin{gathered}
        u=GS/\pi,\qquad w=GE,\qquad W=G\cI=\pi u-\beta w,\\
        w^2=h(u)=\frac{\mathcal N_4(u)}{4u},\qquad
        \mathcal N_4(u)=[u(1+u)+e^2]^2+4(1+u)j^2 .
    \end{gathered}
    \label{eq:flow-energy-surface}
\end{equation}
    Along this surface $W'=\pi-\beta h'/(2w)$ for finite $u\ne0$ and $w\ne0$. Thus
\begin{equation}
    w_\sigma^2=h(u_\sigma),\qquad
    2\pi w_\sigma=\beta h'(u_\sigma).
    \label{eq:canonical-saddle-energy-surface}
\end{equation}
    Eliminating $w_\sigma$ gives the degree-eight equation~\eqref{eq:canonical-degree-eight}. For $u_\sigma\ne0$ and $h(u_\sigma)\ne0$ the unsquared equation selects the sheet and~\eqref{eq:canonical-inverse-map} reconstructs the horizon. At a simple zero of $h$, $\dd W/\dd w=-\beta\ne0$ in the regular coordinate $w$. Multiple zeros can give spurious projected roots. App.~\ref{app:canonical-roots} tests them on the normalized curve and treats the static limit.

\subsubsection{Matching the near-extremal saddle to the static JT black hole} \label{sec:near-extremal-saddle-match}
    Set $\nu=\beta^{-1}$ for $(j,e)\ne(0,0)$. At the physical extremal point $u_0>0$ the branch through $w_0=\sqrt{h(u_0)}>0$ is holomorphic with
\begin{equation}
    w'(u_0)=0,\qquad
    \kappa:=w''(u_0)=\frac{h''(u_0)}{2w_0}>0.
\end{equation}
    For small complex $\nu$, the implicit function theorem gives the unique local solution $u_{\mathrm{NH}}(\nu)$ of $w'(u)=\pi\nu$. With $\lambda=w'''(u_0)$ and $W_0=\pi u_0-\beta w_0$,
\begin{align}
    u_{\mathrm{NH}}-u_0
    &=\frac{\pi\nu}{\kappa}
    -\frac{\lambda\pi^2\nu^2}{2\kappa^3}+O(\nu^3),\nonumber\\
    W_{\mathrm{NH}}-W_0
    &=\frac{\pi^2\nu}{2\kappa}+O(\nu^2),\qquad
    W''(u_{\mathrm{NH}})=-\frac{\kappa}{\nu}+O(1).
    \label{eq:near-extremal-saddle-asymptotics}
\end{align}
    For real $\nu>0$ this is the smooth outer saddle. At the endpoint $W'(u_0)=\pi$ for finite $\beta$. Since $w'=\pi T_H$ and $\dd u/\dd r|_0=2r_0/\Xi_0$ by~\eqref{eq:canonical-derivatives},
\begin{equation}
    \kappa=\frac{\Xi_0V_0}{4r_0A_0},\qquad
    C_{J,Q}=\frac{1}{4G\kappa},\qquad
    r_{\mathrm{NH}}-r_0=\frac{2\pi A_0}{V_0}\nu+O(\nu^2).
    \label{eq:near-extremal-saddle-radius}
\end{equation}
    The inverse map gives $a-a_0,q-q_0=O(\nu^2)$ as in~\eqref{eq:fixed-charge-geometric-scaling}. At fixed $\widehat\beta\ne0$, substituting $\nu=\epsilon V_0/(A_0\widehat\beta)$ from \eqref{eq:action-throat-scaling} recovers \eqref{eq:throat-mini-saddle},
\begin{equation}
    \rho_{+,*}^{\mathrm{JT}}=\frac{2\pi}{\widehat\beta},\qquad
    \frac{r_{\mathrm{NH}}-r_0}{\epsilon}
    =\rho_{+,*}^{\mathrm{JT}}+O(\epsilon).
    \label{eq:near-extremal-saddle-match}
\end{equation}
    From $I_4^{\mathrm{mini}}=-W/G$ and $C_{J,Q}/\beta=\widehat C/\widehat\beta$,
\begin{align}
    I_{4,J,Q}^{\mathrm{mini}}(r_{\mathrm{NH}};\beta)-\beta E_0+S_0
    &=-\frac{2\pi^2\widehat C}{\widehat\beta}+O(\epsilon^2/G),\nonumber\\
    \left.\frac{1}{\widehat C}\partial_{\rho_+}^2
    I_{4,J,Q}^{\mathrm{mini}}\right|_{r=r_{\mathrm{NH}}}
    &=\widehat\beta+O(\epsilon).
    \label{eq:near-extremal-saddle-action-hessian}
\end{align}
    On the opposite sheet a saddle approaches $(u_0,-w_0)$ with $u-u_0=-\pi\nu/\kappa+O(\nu^2)$. Subtraction of the disk reference terms leaves finite normalized action only for the positive-energy saddle, whose coefficient follows from its upward flow.

\subsection{Picard--Lefschetz flow and intersection numbers}
    A flat metric in a regular entropy chart gives
\begin{equation}
    \frac{\dd S}{\dd s}=\eta\,\overline{\partial_S\cI},
    \qquad
    \partial_S\cI=1-\frac{\beta H'}{2\sqrt H},
    \qquad \eta=-1\ \text{(descending)},\quad +1\ \text{(upward)}.
    \label{eq:canonical-flow}
\end{equation}
    At a simple branch point we use the tangent $(2w,h')$ to~\eqref{eq:flow-energy-surface} and the induced metric $|\dd u|^2+|\dd w|^2$. Wherever the tangent is nonzero,
\begin{equation}
    \begin{gathered}
        \mathcal D=2\pi w-\beta h'(u),\qquad B_{\rm g}=4|w|^2+|h'(u)|^2,\\
        \left(\frac{\dd u}{\dd s},\frac{\dd w}{\dd s}\right)
        =\eta\,\frac{\overline{\mathcal D}}{B_{\rm g}}(2w,h'(u)),\qquad
        \frac{\dd W}{\dd s}=\eta\frac{|\mathcal D|^2}{B_{\rm g}}.
    \end{gathered}
    \label{eq:regular-canonical-flow}
\end{equation}
    The identity $2w\dot w=h'\dot u$ keeps the flow on the surface, with constant $\Imag W$ and monotone $\Real W$. Away from ramification it reparametrizes the flat-$u$ trajectory. At simple zeros of $h$ the projection turns smoothly, with $\dot u=0$ and $\dot w=-\eta\overline\beta$. Equivalently, lift $W=W_\sigma+\eta t$ for $t>0$ by continuing roots of
\begin{equation}
    4u(\pi u-W)^2-\beta^2\mathcal N_4(u)=0,\qquad
    w=\frac{\pi u-W}{\beta}.
    \label{eq:inverse-action-quartic}
\end{equation}
    Continuing $(u,w)$ tracks the sheet across projected cuts. At a simple saddle the descending directions are $\pm d_\sigma$, with $d_\sigma=i\exp[-i\arg(W''_\sigma)/2]$ up to sign. Orient $\mathcal J_\sigma$ by $d_\sigma$ and its upward dual $\mathcal K_\sigma$ by $i d_\sigma$, so $\langle\mathcal J_\sigma,\mathcal K_\sigma\rangle=+1$. On both contributing branches we choose $\Real d_\sigma>0$ and continue in $T$.

\subsubsection{Oriented intersections and the endpoint}
    Orient $[u_0,\infty)$ by increasing $u$. For $u>u_0$, $w'(u)>0$ and $\Imag\beta\ne0$ make $\Imag W=-\Imag\beta\,w(u)$ strictly monotone. Each saddle phase thus admits at most one candidate upward crossing,
\begin{equation}
    w_x=-\frac{\Imag W_\sigma}{\Imag\beta}>w_0,\qquad
    h(u_x)=w_x^2,\quad u_x>u_0,\qquad
    \Real W_x>\Real W_\sigma,\quad W_x=\pi u_x-\beta w_x .
    \label{eq:canonical-intersection}
\end{equation}
    The crossing occurs precisely if the horizontal segment from $W_x$ to $W_\sigma$ lifts from $(u_x,w_x)$ to $(u_\sigma,w_\sigma)$. For transverse crossings,
\begin{equation}
    n_\sigma=\langle\cC,\mathcal K_\sigma\rangle
    =\sum_{p\in\cC\cap\mathcal K_\sigma}
    \operatorname{sgn}\det[\,T_\cC\ T_{\mathcal K_\sigma}\,]_p .
    \label{eq:canonical-signed-count}
\end{equation}
    Multiply the oriented upward arm's sign by that of $\Imag(\dd u/\dd\Real W)=\Imag\beta\,w'(u_x)/|\pi-\beta w'(u_x)|^2$ to obtain the crossing sign. Lift $W=W_0-t$ from $(u_0,w_0)$ to define $\Gamma_0$, with $W_0=\pi u_0-\beta w_0$. If the endpoint phase differs from all critical phases, $\Gamma_0$ reaches a decay end without upward intersections, giving
\begin{equation}
    [\cC]=[\Gamma_0]+\sum_\sigma n_\sigma[\mathcal J_\sigma].
    \label{eq:canonical-relative-cycle}
\end{equation}
    App.~\ref{app:canonical-roots} checks the full sum by direct integration.

\subsubsection{Stokes connections and changes of dominance}
    An ordinary Stokes wall requires $\Imag(W_\sigma-W_\tau)=0$ and a descending connection~\cite{Witten:2010cx,Singhi:2025rfy},
\begin{equation}
    W(t)=W_\sigma-t,\qquad 0<t<\Real(W_\sigma-W_\tau),\qquad
    (u,w):\ (u_\sigma,w_\sigma)\longrightarrow(u_\tau,w_\tau).
    \label{eq:numeric-stokes-bvp}
\end{equation}
    We lift this interval from $\sigma$ to test for a descending connection to $\tau$. For endpoint connections we start at $W_0$ on $\Gamma_0$. At an anti-Stokes crossing two contributing saddles satisfy $\Real(W_\sigma-W_\tau)=0$ and can exchange exponential dominance at fixed intersection numbers. For the same distinction in the AdS spectral form factor see Ref.~\cite{Barbon:2026tri}. Fluctuation prefactors matter for height differences of order $G$. The finite-$G$ integral is holomorphic for $\Real\beta>0$. Thermal AdS requires a separate sector weight~\cite{Kolanowski:2026gii}.

\subsection{Saddle contributions along the cooling path}
    At $(j,e)=(0.01,0.1)$ the endpoint is $u_0=0.02125842$. On the real outer branch $T_H=w'/\pi$, so $w''(u)=0$ at the folds $T_{\min}=0.27023232$ and $T_{\max}=0.29255585$. Between them the fixed-charge heat capacity is positive for the small ($A$) and large ($B$) black holes and negative on the intermediate branch. The actions of $A$ and $B$ agree at $T_{\rm eq}=0.27617195$. For complex folds see Ref.~\cite{Lee:2026vje}.

\begin{figure}[tbp]
    \centering
    \includegraphics[width=\textwidth]{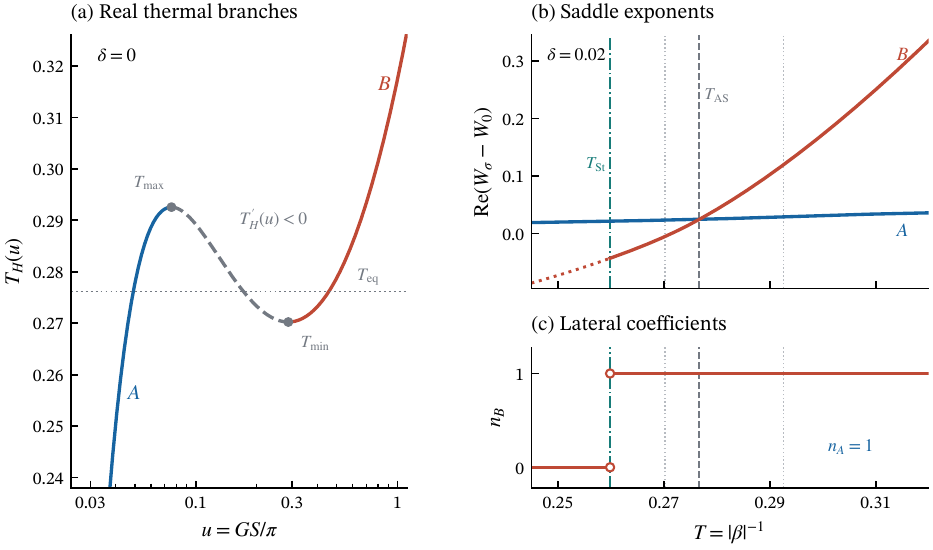}
    \caption{Cooling at $(j,e)=(0.01,0.1)$. (a) For real $\beta$ the small and  large branches coexist at $T_{\rm eq}=0.27617195$. Dashes indicate negative  heat capacity. (b) At $\arg\beta=0.02$ the heights above the endpoint give  weights $\exp[\Real(W_\sigma-W_0)/G]$. Both saddles contribute at  $T_{\rm AS}=0.27670617$ (dashed). The dotted segment has $n_B=0$.  (c) At $T_{\rm St}=0.25984547$ (dash-dotted), $n_B$ falls from one to zero.  Open circles mark lateral values. Faint dotted lines in (b,c) mark the real folds.}
    \label{fig:canonical-thermal-scan}
\end{figure}

\begin{figure}[tbp]
    \centering
    \includegraphics[width=\textwidth]{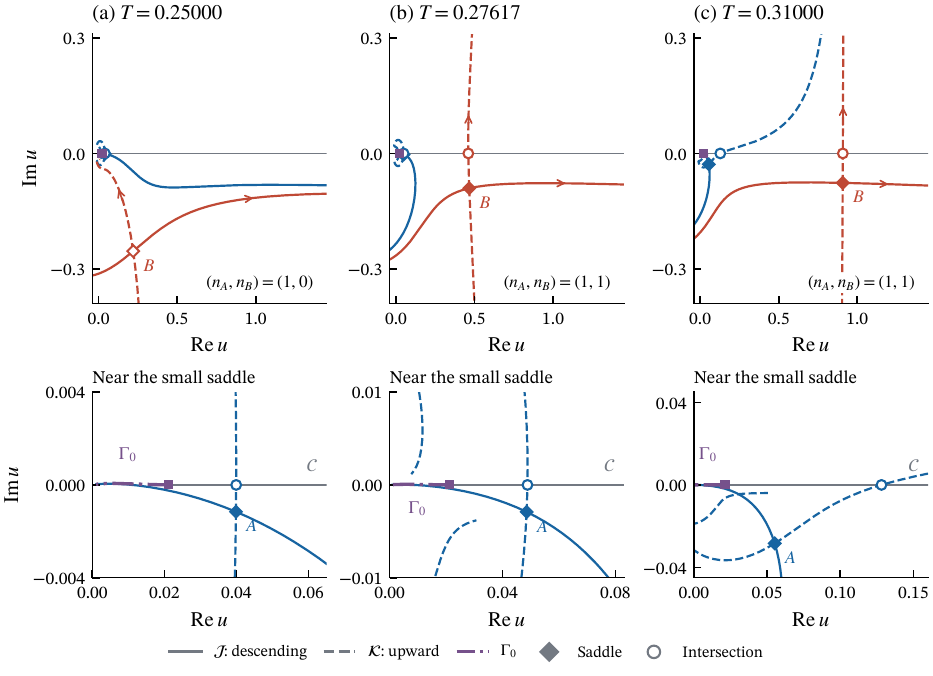}
    \caption{Entropy-plane projections of descending (solid) and upward (dashed)  arms of $A$ (blue) and $B$ (red) at $(j,e,\delta)=(0.01,0.1,0.02)$ to action  distance $0.95$ at fixed $\beta$. The middle column uses $T_{\rm eq}$.  The upper panels share a scale and the lower panels magnify $A$. Filled and hollow  diamonds denote $n_\sigma=1$ and $0$. Open circles mark upward intersections  with $\cC$ (grey) on the energy surface. The endpoint chain $\Gamma_0$ (purple  dash-dotted) starts at $u_0$ (square). Arrows point away from each saddle.}
    \label{fig:canonical-flows}
\end{figure}

\begin{figure}[tbp]
    \centering
    \includegraphics[width=\textwidth]{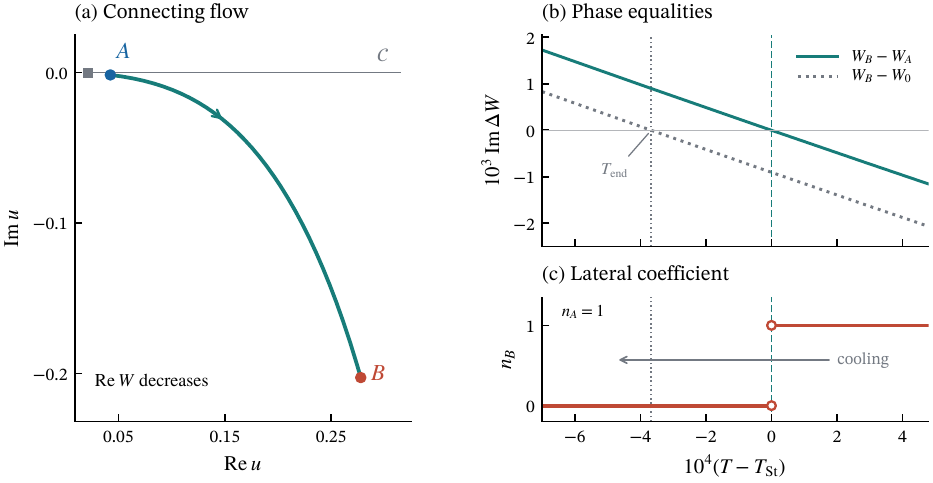}
    \caption{Stokes transition at $(j,e,\delta)=(0.01,0.1,0.02)$. (a) Descending  $A\to B$ connection at fixed $T_{\rm St}=0.2598454678$ and  $\beta=e^{i\delta}/T_{\rm St}$. The grey contour starts at $u_0$ (square).  (b) The phases of $A,B$ coincide at $T_{\rm St}$ (dashed). At  $T_{\rm end}=0.2594783694$ (dotted), $B$ shares the endpoint phase.  Only the first equality yields a connection. (c) On cooling through the wall,  $n_B:1\to0$ with $n_A=1$. Open endpoints mark lateral values.}
    \label{fig:canonical-stokes}
\end{figure}

    At $\delta=0.02$ we find $n_A=1$ throughout $0.245\le T\le0.32$. The coefficients of the six saddles other than $A$ and $B$ vanish at all 214 values of $T$. At the anti-Stokes temperature $T_{\rm AS}=0.27670617$, $A$ and $B$ have equal exponential weight. On cooling through $T_{\rm AS}$, $A$ becomes dominant with both intersection numbers still unity (Figs~\ref{fig:canonical-thermal-scan}~and~\ref{fig:canonical-flows}).
    Of the eight phase equalities found on cooling from $T=0.28$ to $0.000625$ at $\delta=0.02$, only the $A\to B$ connection changes a coefficient. The descending arm from $A$ reaches $B$ at $T_{\rm St}=0.2598454678$, below the lower real spinodal (Fig.~\ref{fig:canonical-stokes}). Here $A$ already dominates. Below the wall $B$ persists as a complex saddle with $n_B=0$, while $n_A=1$. At $T=0.2594783694$, $B$ shares the endpoint phase, but the endpoint lift reaches a different point of equal action on the energy surface. At $\delta=0.001$, a $B\to A$ connection above the upper spinodal at $T=0.3034281426$ gives $(n_A,n_B)=(1,1)\to(0,1)$ on warming.
    Direct entropy integration confirms the cycle sum across the lower wall (App.~\ref{app:canonical-roots}, table~\ref{tab:canonical-counts}). Holomorphy gives identical lateral limits on the real axis despite the change of thimble basis.

\subsubsection{Change of thimble basis at the Stokes wall} \label{sec:canonical-cooling}
    At the lower wall ($\delta=0.02$) the descending thimble of $A$ changes its decay end. Let $P$ denote the end over $u=0$ and $D_\uparrow,D_+$ the infinity ends at projected angles $(2\pi-2\delta)/3,-2\delta/3$. Then $\mathcal{J}_A:P\to D_\uparrow$ above the wall and $\mathcal J_A:P\to D_+$ below (Fig.~\ref{fig:canonical-cooling}(b)). Throughout, $\mathcal{J}_B:D_\uparrow\to D_+$ and $\Gamma_0:u_0\to P$. The unique connecting lift makes the jump in $\mathcal J_A$ a multiple of $\mathcal J_B$. The oriented ends fix the sign,
\begin{equation}
    [\mathcal J_A^{\rm cold}]=[\mathcal J_A^{\rm warm}]
    +[\mathcal J_B^{\rm warm}],\qquad
    [\mathcal J_B^{\rm cold}]=[\mathcal J_B^{\rm warm}].
    \label{eq:cooling-stokes-transformation}
\end{equation}
    Transporting the contour across the wall~\cite{Witten:2010cx} gives
\begin{equation}
    [\cC]=[\Gamma_0]+[\mathcal J_A^{\rm warm}]+[\mathcal J_B^{\rm warm}]
    =[\Gamma_0]+[\mathcal J_A^{\rm cold}]
    \label{eq:cooling-contour-decomposition}
\end{equation}
    in the warm and cold bases. The connecting lift and oriented ends together identify the cycles on this genus-two surface (App.~\ref{app:canonical-roots}). Near extremality the surviving saddle has $u_A-u_0=O(T)$ and $w_A-w_0=O(T^2)$ by~\eqref{eq:near-extremal-saddle-asymptotics} with $\nu=Te^{-i\delta}$. At fixed $G$ its distance to the endpoint thus falls below the Gaussian width $\sqrt{G/|W''(u_A)|}=\sqrt{GT/\kappa}\,[1+O(T)]$ (Sec.~\ref{sec:endpoint-benchmark}). With $\epsilon=A_0T/V_0$, $\widehat\beta=e^{i\delta}$. At $T=0.000625$ the horizon displacement $r_A-r_0$ and the action relative to extremality agree with their JT limits~\eqref{eq:near-extremal-saddle-match} and~\eqref{eq:near-extremal-saddle-action-hessian} to relative errors of $1.06\times10^{-3}$ and $8.48\times10^{-4}$, respectively.

\subsubsection{Thimble limit in the JT coordinate} \label{sec:jt-thimble-limit}
    For $\Delta u=\pi T/\kappa$ and $b=e^{i\delta}$, set $z=(u-u_0)/\Delta u=|\widehat\beta|\rho_+/(2\pi)+O(T)$. On the positive-energy sheet,
\begin{equation}
    F_T(z):=\frac{W-W_0}{\pi\Delta u}
    =F_{\rm JT}(z)+O(T),\qquad F_{\rm JT}(z)=z-\tfrac12 b z^2 .
    \label{eq:scaled-throat-exponent}
\end{equation}
    Analyticity extends this expansion through two derivatives on each fixed $z$ disk. At the saddle $z_A=b^{-1}+O(T)$, $F_T''(z_A)=-b+O(T)$, so $F_T(z_A)-F_T(z)$ has a double zero there. Define
\begin{equation}
    g_T(z)=\frac{2[F_T(z_A)-F_T(z)]}{(z-z_A)^2},
    \quad
    \zeta_T=(z-z_A)\sqrt{g_T},\quad
    F_T(z)=F_T(z_A)-\tfrac12\zeta_T^2 .
    \label{eq:exact-throat-morse-coordinate}
\end{equation}
    Here $g_T=b+O(T)$ extends across $z_A$. The square root tending to $b^{1/2}=e^{i\delta/2}$ gives $\zeta_T'=b^{1/2}+O(T)$. Integration along straight segments gives injectivity for small $T$ on any fixed disk. A sufficiently large disk covers any bounded segment of the limiting flow. At action distance $t=|F_T(z)-F_T(z_A)|$, the descending and upward arms have $\zeta_T=\pm\sqrt{2t}$ and $\zeta_T=\pm i\sqrt{2t}$, respectively. In the $z$ plane they approach the lines
\begin{equation}
    \mathcal J_{\rm JT}:\ z=b^{-1}+b^{-1/2}s,\qquad
    \mathcal K_{\rm JT}:\ z=b^{-1}+i b^{-1/2}s,\qquad s\in\mathbb R .
    \label{eq:jt-limiting-thimbles}
\end{equation}
    Both are oriented by increasing $s$. At equal $t$ the error in $z$ is uniformly $O(T)$ on bounded intervals including $t=0$.

\begin{figure}[!tbp]
    \centering
    \includegraphics[width=\textwidth]{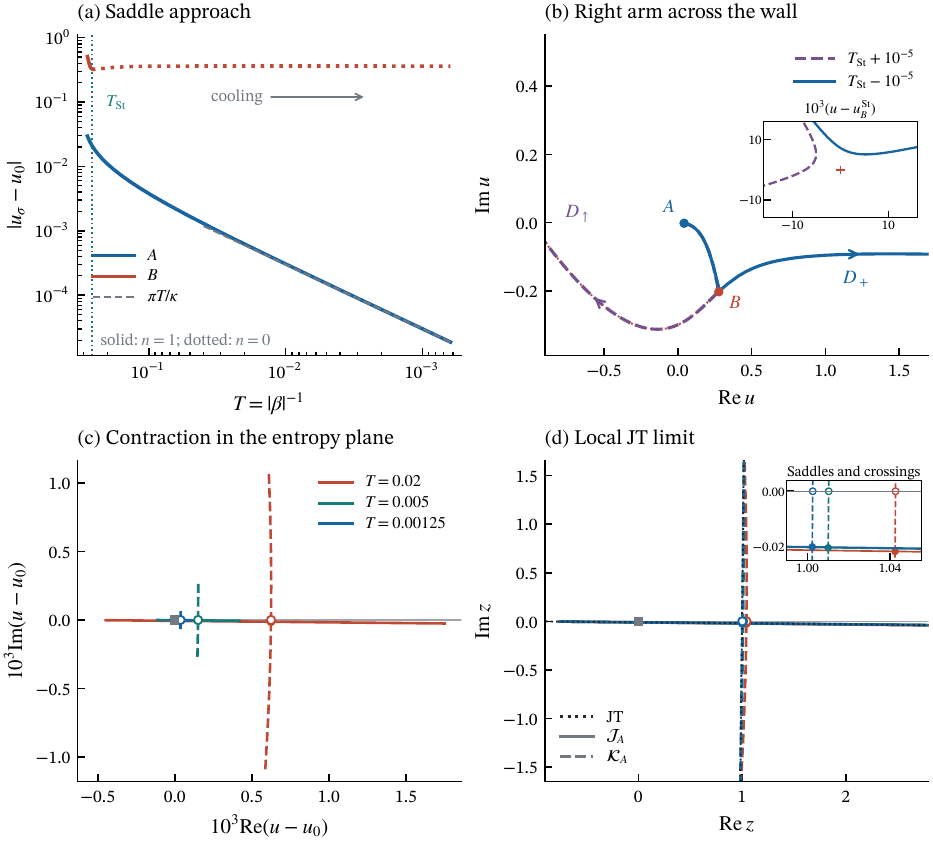}
    \caption{Cooling at $(j,e,\delta)=(0.01,0.1,0.02)$. (a) Distances from $u_0$  for contributing (solid) and absent (dotted) saddles, with $T_{\rm St}$ marked.  (b) The right descending arm of $A$ reaches $D_\uparrow$ at $T_{\rm St}+10^{-5}$  (purple dashed) and $D_+$ at $T_{\rm St}-10^{-5}$ (blue solid). Both pass  near $u_B^{\rm St}$ (inset, cross). Red dots trace the warm descending arms of $B$.  Arrows follow decreasing $\Real W$. (c,d) Descending (solid) and upward (dashed)  arms for $0\le t\le1.55$ before and after rescaling to $z=\kappa(u-u_0)/(\pi T)$.  Squares mark the endpoint, filled circles the saddles and open circles the  crossings (inset in d). Black dotted lines give the JT directions.}
    \label{fig:canonical-cooling}
\end{figure}

    The endpoint chain follows $F_T(z)=-t$ from $z=0$, with JT limit
\begin{equation}
    z_{{\rm end},{\rm JT}}(t)=\frac{1-\sqrt{1+2bt}}{b},\qquad
    t\ge0,\qquad z_{{\rm end},{\rm JT}}(0)=0 .
    \label{eq:jt-endpoint-flow}
\end{equation}
    The initial condition fixes the square-root branch. Since $F'_{\rm JT}=\sqrt{1+2bt}\ne0$ along the lift for $|\delta|<\pi/2$, the $O(T)$ estimate holds on bounded $t$ intervals. The left arm of $\mathcal J_{\rm JT}$ shares the endpoint chain's decay sector and the right arm that of the physical half-line. Orienting the chain away from $z=0$ gives $[\cC_{\rm JT}]=[\Gamma_0^{\rm JT}]+[\mathcal J_{\rm JT}]$. The upward line crosses the positive real axis at $z=1$. For increasing $z$ on the half-line the crossing determinant is $\cos(\delta/2)>0$ and the rescaled height above the saddle is $\Real[F_{\rm JT}(1)-F_{\rm JT}(b^{-1})]=1-\cos\delta$. For fixed $0<|\delta|<\pi/2$ the crossing persists at small $T$. Strict phase monotonicity on the physical contour ensures uniqueness, hence $n_A=+1$ (Fig.~\ref{fig:canonical-cooling}(d)).

    For $(j,e)=(0.01,0.1)$ and fixed $0<\delta<\pi/2$, the other seven saddles have no upward crossing at sufficiently small $T$. The alternating signs of $\mathcal P_4$ at $u=-1,-0.9,-0.1,0,1$ give three simple negative roots and the extremal root $u_0$, with one saddle per sheet near each root. The saddle approaching $(u_0,-w_0)$ requires $w_x\to-w_0$, outside the physical range $w_x\ge w_0$. At the negative roots, \eqref{eq:canonical-dimensionless-mass} gives $h<0$, so $w_\sigma\to iv$ with $v$ real and nonzero. Phase matching requires $w_x=v\cot\delta+O(T)$, outside the physical range for $v<0$. For $v>0$ any candidate in range has bounded $u_x$ and
\begin{equation}
    \Real(W_x-W_\sigma)=-\frac{v}{T\sin\delta}+O(1)<0 .
\end{equation}
    This sign excludes an upward crossing, which requires a positive height difference, and a descending connection from the endpoint when $w_x=w_0$. The small saddle's phase $\Imag F_T(z_A)=-\tfrac12\sin\delta+O(T)$ differs from the zero endpoint phase. Thus $[\cC]=[\Gamma_0]+[\mathcal J_A]$ is the full cold contour.

    At the two lowest temperatures in table~\ref{tab:throat-curve-errors}, halving $T$ roughly halves all three deviations, consistent with $O(T)$ (Fig.~\ref{fig:canonical-cooling}(c,d)). The throat fixes the local crossing at $A$. The jump~\eqref{eq:cooling-stokes-transformation} requires the connection to $B$ outside it. As $\delta\to0^+$ the endpoint phase gap and crossing height vanish. Reaching the real axis would require estimates uniform in $\delta$.
\begin{table}[!htbp]
    \centering
    \begin{tabular}{c|ccc}
        \hline
        $T$ & Descending arms & Upward arms & Endpoint lift \\
        \hline
        $0.02$ & $1.63\times10^{-1}$ & $7.56\times10^{-2}$ & $7.25\times10^{-3}$ \\
        $0.005$ & $3.91\times10^{-2}$ & $1.83\times10^{-2}$ & $1.80\times10^{-3}$ \\
        $0.00125$ & $9.67\times10^{-3}$ & $4.54\times10^{-3}$ & $4.50\times10^{-4}$ \\
        $0.000625$ & $4.83\times10^{-3}$ & $2.27\times10^{-3}$ & $2.25\times10^{-4}$ \\
        \hline
    \end{tabular}
    \caption{Convergence to the JT contours at $(j,e,\delta)=(0.01,0.1,0.02)$. Maximum $|z_{\rm exact}-z_{\rm JT}|$ over 401 equally spaced values of $t$ in $0\le t\le1.55$. The comparison at equal normalized action distance $t$ includes both arms of each saddle cycle.}
    \label{tab:throat-curve-errors}
\end{table}

\section{KSW allowability of saddles and contour representatives} \label{sec:ksw}
    Kontsevich--Segal--Witten (KSW) allowability depends on the real section of the four-dimensional metric. We test the corotating exterior, throat and off-shell lifts of the entropy contour. The relation between allowability and saddle selection also arises in the gravitational index~\cite{BenettiGenolini:2025jwe,Kolanowski:2026ylt}.

\FloatBarrier
\subsection{Real exterior, throat and charge bounds}
    On the volume branch continued from a positive Euclidean metric, $\Real(\sqrt{\det g}\,\wedge^p g^{-1})$ must be positive on nonzero real $p$-forms for every $p$~\cite{Kontsevich:2021dmb,Witten:2021nzp}. For diagonal entries $\lambda_\mu$ in a real basis the condition reads
\begin{equation}
    \sum_{\mu=1}^{4}|\arg\lambda_\mu|<\pi.
    \label{eq:ksw}
\end{equation}

\subsubsection{Corotating exterior}
    For real black hole parameters, set $t=-i\tau$ with $\psi=\varphi+i\Omega_H^{\rm BL}\tau$ real. Thermal identification shifts $\tau$ by $\beta_H$ at fixed $\psi$. Off the bolt and axes, the radial and polar directions are positive. The time--azimuthal block $N^2\dd\tau^2+B(\dd\psi-iv\dd\tau)^2$ has $N^2,B>0$, real $v$ and positive determinant $N^2B$, ensuring positivity for scalars and area forms. On one-forms the inverse block has real part $\operatorname{diag}(N^{-2},B^{-1}-v^2N^{-2})$. Wedging with radial and polar forms covers all remaining degrees. Thus KSW positivity is equivalent to timelikeness of the Lorentzian horizon generator $\chi$~\cite{Witten:2021nzp, Jones:2025gno}. Write $r=r_+$ and $\Sigma_+=r^2+a^2\cos^2\theta$. The axial numerator divided by $\sin^2\theta$ satisfies $\Delta_\theta(R^2+a^2)^2-a^2\sin^2\theta\,\Delta_R\ge (R^2+a^2)\Xi\Sigma>0$ since $2mR-q^2>0$ for $R\ge r$. The generator norm gives
\begin{equation}
    N^2-Bv^2=-g_L(\chi,\chi)
    =\frac{\Delta_R\Sigma_+^2
    -a^2\Delta_\theta\sin^2\theta\,(R^2-r^2)^2}{\Sigma A^2},
    \qquad A=r^2+a^2 .
    \label{eq:ksw-chi-norm}
\end{equation}
    Here $N$ is the lapse, $v$ the corotating angular shift and $B$ the azimuthal component. From~\eqref{eq:kn-metric},
\begin{equation}
    B=g_{\varphi\varphi}
    =\frac{\sin^2\theta}{\Sigma\Xi^2}
    \left[\Delta_\theta(R^2+a^2)^2
    -a^2\Delta_R\sin^2\theta\right].
\end{equation}
    Since $\Delta_\theta\sin^2\theta/\Sigma_+^2$ peaks at the equator, timelikeness at all angles for $R>r$ requires
\begin{equation}
    \frac{\Delta_R}{(R^2-r^2)^2}
    =1+\frac{1+a^2+2r^2+\Delta'_R(r)/(R-r)}{(R+r)^2}
    >\frac{a^2}{r^4}.
    \label{eq:ksw-real-radial}
\end{equation}
    Since $\Delta'_R(r)\ge0$ on the outer branch, the left-hand side decreases strictly to one. For $r^2\ge|a|$ all finite $R>r$ pass. Strict boundary positivity requires $r^2>|a|$, equivalently $|\Omega_H|<1$~\cite{Hawking:1999dp,Winstanley:2001nx}. At equality $\chi$ is null at the boundary equator. For nonextremal horizons with $r^2<|a|$, the left-hand side diverges at $r$ and crosses the threshold once, beyond which $\chi$ is spacelike at the equator. Cartesian frames cover the nonextremal bolt and axes. The extremal horizon lies at infinite distance.

\subsubsection{Near-extremal throat}
    With the corotating angle of~\eqref{eq:throat-euclidean-identification}, the four-dimensional throat has time--azimuthal block
\begin{equation}
    \frac{\Sigma_0}{V_0}(\rho^2-\rho_h^2)\dd\widehat\tau^2
    +\frac{\Delta_{\theta0}\sin^2\theta\,A_0^2}{\Sigma_0\Xi_0^2}
    \left[\dd\psi-ik(\rho-\rho_h)\dd\widehat\tau\right]^2.
    \label{eq:ksw-throat-block}
\end{equation}
    The shift-to-lapse ratio peaks at the equator,
\begin{equation}
    \frac{Bv^2}{N^2}
    =\frac{4a_0^2r_0^2\Delta_{\theta0}\sin^2\theta}{V_0\Sigma_0^2}
    \frac{\rho-\rho_h}{\rho+\rho_h},\qquad
    \max_\theta\frac{Bv^2}{N^2}
    =\gamma_0\frac{\rho-\rho_h}{\rho+\rho_h},
    \quad \gamma_0=\frac{4a_0^2}{V_0r_0^2}.
    \label{eq:ksw-throat-ratio}
\end{equation}
    For $\rho_h>0$ the maximum rises from zero to $\gamma_0$, remaining uniformly below one for $\gamma_0<1$ and strictly below one at finite radius for $\gamma_0=1$. For $\gamma_0>1$ it reaches one at
\begin{equation}
    \frac{\rho_{\rm fail}}{\rho_h}=\frac{\gamma_0+1}{\gamma_0-1}.
    \label{eq:ksw-throat-failure}
\end{equation}
    The fibre supplies the rotation bound. At $a_0=0$ the lift is the allowable product AdS$_2\times S^2$. Write $x=r-r_0=\epsilon\rho_h+O(\epsilon^2)$ and $B_0=1+a_0^2+2r_0^2$. For $\gamma_0>1$ the full exterior first saturates at $R_{\rm fail}=r_0+x(\gamma_0+1)/(\gamma_0-1)+O(x^2)$. At $\gamma_0=1$ saturation occurs in the throat--exterior overlap. Balancing $\Delta'_R(r)/(R-r)$, with $\Delta'_R(r)=2V_0x+O(x^2)$, against the linear variation of the extremal term in~\eqref{eq:ksw-real-radial} gives
\begin{equation}
    R_{\rm fail}-r_0=\sqrt{\frac{2V_0r_0}{B_0}\,x}+O(x).
    \label{eq:ksw-marginal-overlap}
\end{equation}
    For $\gamma_0<1$ and $r_0^2<|a_0|$, \eqref{eq:ksw-real-radial} at $r=r_0$ gives $R_{\rm fail}\to\sqrt{B_0/(a_0^2/r_0^4-1)}-r_0>r_0$. For $r_0^2\ge|a_0|$, $\gamma_0<1$ and all finite exterior radii pass. In the directly extremal throat ($\rho_h=0$ at fixed $\rho>0$) the equatorial ratio is $\gamma_0$, so strict positivity requires $\gamma_0<1$~\cite{Compere:2012jk}.

\subsubsection{Charge classification} \label{sec:ksw-charge-regions}
\begin{figure}[tbp]
    \centering
    \includegraphics[width=\textwidth]{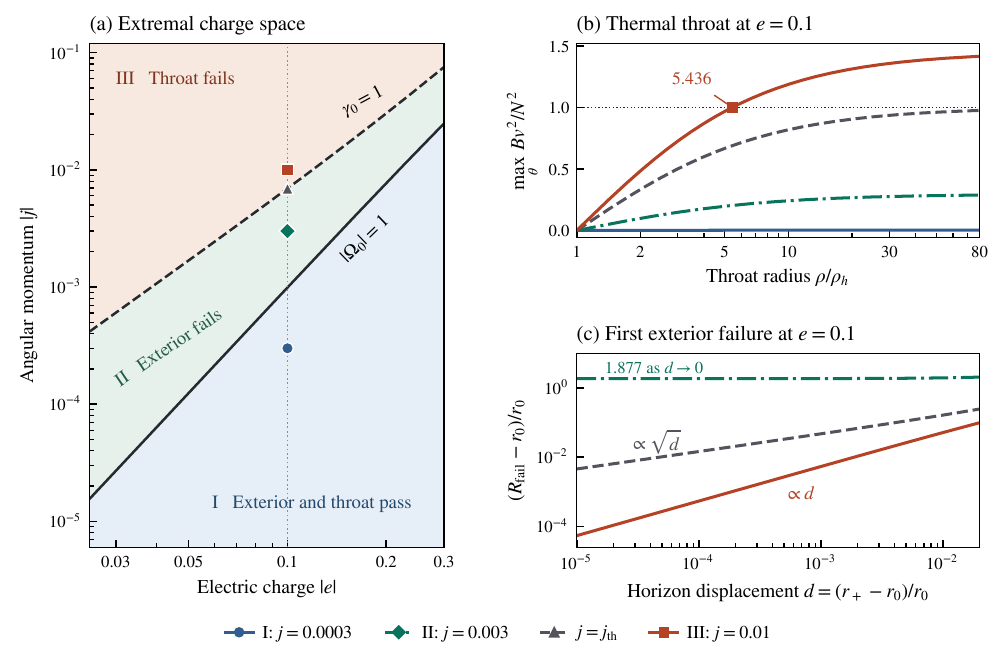}
    \caption{First loss of KSW positivity on the real corotating section.  (a) Saturation at the conformal boundary ($|\Omega_0|=1$, solid) and  outer end of the thermal throat ($\gamma_0=1$, dashed). Symbols at  $|e|=0.1$ identify the examples in (b,c). (b) The equatorial ratio reaches  one at $\rho/\rho_h=5.436$ for $j=0.01$. (c) First exterior saturation  radius from~\eqref{eq:ksw-real-radial}. As $d=(r_+-r_0)/r_0\to0$,  $(R_{\rm fail}-r_0)/r_0$ approaches $1.877$ at $j=0.003$ and scales as  $\sqrt d$ at $j=j_{\rm th}$ and as $d$ at $j=0.01$. At $j=0.0003$ no finite radius saturates the bound.}
    \label{fig:ksw-charge-regions}
\end{figure}

    For the thresholds in $(|j|,|e|)$, set $x=r_0^2$, $a=|a_0|$. Extremality gives
\begin{equation}
    e^2=\frac{x(1+a^2+3x)-a^2}{(1-a^2)^2},\qquad
    |j|=\frac{a\sqrt{x}(1+a^2+2x)}{(1-a^2)^2}.
    \label{eq:ksw-extremal-charge-map}
\end{equation}
    Boundary saturation at $a=x$ gives $e^2=x/(1-x)^2$ and $|j|=x^{3/2}/(1-x)^2$. Throat saturation at $a^2=x(1+6x)/(4-x)$ gives $e^2=3x(4-x)/[4(2-3x)^2]$. For $e\ne0$ the thresholds are
\begin{align}
    x_{\partial}&=\left(\frac{2|e|}{1+\sqrt{1+4e^2}}\right)^2,
    &j_{\partial}(e)&=\frac{x_{\partial}^{3/2}}{(1-x_{\partial})^2},
    \nonumber\\
    x_{\rm th}&=\frac{8e^2}{12e^2+3+\sqrt{9+60e^2}},
    &j_{\rm th}(e)&=
    \frac{x_{\rm th}\sqrt{(1+6x_{\rm th})(4-x_{\rm th})}}
    {(2-3x_{\rm th})^2}.
    \label{eq:ksw-charge-thresholds}
\end{align}
    At $|a_0|=r_0^2=x$, $\gamma_0=4x/(1+6x+x^2)<1$. Uniqueness of each threshold in~\eqref{eq:ksw-charge-thresholds} for $|e|>0$ then implies $j_\partial<j_{\rm th}$. In region I of Fig.~\ref{fig:ksw-charge-regions} ($|j|<j_\partial$), the exterior, boundary and throat are allowable. In region II ($j_\partial<|j|<j_{\rm th}$), the throat passes and the first exterior failure stays a finite radial distance from $r_0$ as $r\to r_0$. In region III ($|j|>j_{\rm th}$), positivity fails within the thermal throat. At $e=0$ all regular rotating extremal solutions lie in III by~\eqref{eq:ksw-extremal-charge-map}. The neutral static solution has no finite-area extremal horizon. At $|e|=0.1$, $j_\partial=0.0009901951$ and $j_{\rm th}=0.0069303396$, placing $|j|=0.0003$ in region I. For $|j|=0.003$, $\gamma_0=0.29494$ and $R_{\rm fail}/r_0=2.87749$ at extremality. For $|j|=0.01$, $\rho_{\rm fail}/\rho_h=5.43602$ in the thermal throat.

\subsection{Complex thermal saddles}
    We now apply the KSW criterion to the metrics of the complex black hole saddles found in Sec.~\ref{sec:stokes}. A violation at the AdS boundary rules out an allowable exterior on the chosen real section. When the boundary bound holds strictly, we must still check the metric throughout the bulk.

\subsubsection{The throat section and the boundary obstruction}
    On the smooth saddles of Sec.~\ref{sec:stokes}, $\rho_h=2\pi/\widehat\beta$ to leading order. Set $\rho=\rho_h\cosh s$, $\vartheta=\rho_h\widehat\tau$ and take $(s,\vartheta,\theta,\psi)$ real, with $\vartheta\sim\vartheta+2\pi$. The base $(\Sigma_0/V_0)(\dd s^2+\sinh^2s\,\dd\vartheta^2)$ and fibre $\dd\psi-ik(\cosh s-1)\dd\vartheta$ are regular at the origin. The phase of $\rho_h$ cancels, so~\eqref{eq:ksw-throat-ratio} holds with $\rho/\rho_h=\cosh s$. On the exact section $R=r_*(\beta)+\epsilon\rho_h(\cosh s-1)$ with $\vartheta=2\pi\tau/\beta$ and the exact corotating angle, the metric converges on bounded exterior throat patches. Strict positivity or a negative direction persists pointwise for small $\epsilon$. A zero limiting eigenvalue requires subleading terms.

    Continue the round nonrotating AdS$_4$ boundary of Sec.~\ref{sec:minisuperspace}, keeping $\Theta,\vartheta$ real and the real corotating angle fixed under thermal identification. For $c=\beta/(2\pi)$,
\begin{equation}
    g_\partial=c^2\dd\vartheta^2+\dd\Theta^2+
    \sin^2\Theta\,(\dd\psi-i c\Omega_H\dd\vartheta)^2 .
    \label{eq:ksw-complex-boundary-metric}
\end{equation}
    Take $\Omega_H$ on the saddle's energy sheet and volume density $c\sin\Theta$. For thermal and azimuthal one-forms, division by $\sin\Theta>0$ gives
\begin{equation}
    \begin{pmatrix}
        \Real(c^{-1}) & -\Imag\Omega_H\\
        -\Imag\Omega_H & \Real[c(\csc^2\Theta-\Omega_H^2)]
    \end{pmatrix}.
    \label{eq:ksw-complex-boundary-form}
\end{equation}
    The determinant $\cos^2\delta\,\csc^2\Theta-[\Real(e^{i\delta}\Omega_H)]^2$, $\delta=\arg\beta$, is minimal at the equator. For $\Real\beta>0$ the first diagonal entry and the scalar and area components are positive. Two-forms with a polar leg inherit this matrix, so the boundary condition is
\begin{equation}
    |\Real(\beta\Omega_H)|<\Real\beta.
    \label{eq:ksw-complex-boundary-bound}
\end{equation}
    A strict violation persists just inside the boundary, ruling out an allowable exterior on this section. Equality is marginal. Strict boundary positivity still leaves the bulk to test. The gravitational index obeys a related angular potential bound~\cite{Billiato:2026ksz}.

\paragraph{Obstruction in the canonical benchmark.}
    On the fixed-$(J,Q)$ outer branch $r^2$ increases with $u$ while $|a|=|j|/w(u)$ decreases. For $r_0^2<|a_0|$ the unique crossing $r^2=|a|$ satisfies $u\,p(u)^2=4j^2(1+u)$. At $(j,e)=(0.01,0.1)$ it occurs at $u=0.06601286$, $T_H=0.29132995$. Black holes at a common temperature must be tested separately. Here $r_0=0.12295159$, $a_0=0.07754669$, $\Omega_0=3.72535710$ and $\gamma_0=1.45085484$. At $T=0.000625$ the exact saddle passes all equatorial form tests at $\cosh s=2$, but a one-form direction is negative at $\cosh s=10$, consistent with Fig.~\ref{fig:ksw-charge-regions}. Along the cooling path at $\delta=0.02$, we find that the ratio $|\Real(\beta\Omega_H)|/\Real\beta$ ranges from $1.39441$ to $3.72214$ for the small black hole $A$. In every case $A$ violates the boundary bound, including below the Stokes wall, where it alone contributes. For the large black hole $B$ we find values between $0.04974$ and $0.07160$ when $n_B=1$.

\subsubsection{Globally allowable saddles and a Stokes jump} \label{sec:ksw-global-section}
    At $(j,e)=(0.0003,0.1)$, below $j_{\partial}(e)$, we have
\begin{equation}
    r_0=0.098614997,\qquad a_0=0.0029840143,\qquad
    \Omega_0=0.30954271,\qquad \gamma_0=0.0034605338.
    \label{eq:ksw-slow-extremal-data}
\end{equation}
    Reconstruct $r,a$ on the smooth saddle, set $c=\beta/(2\pi)$ and take the exterior section
\begin{equation}
    \begin{gathered}
        L(\Theta)=\sqrt{1-a^2\sin^2\Theta},\qquad
        R=r+L(\Theta)x,\qquad x\ge0,\\
        \tan\theta=\sqrt{\Xi}\tan\Theta,\qquad
        \tau=c\vartheta,\qquad
        \varphi=\psi-i c\Omega_H^{\rm BL}\vartheta,\qquad
        \vartheta\sim\vartheta+2\pi .
    \end{gathered}
    \label{eq:ksw-global-pullback}
\end{equation}
    Continue the angles from $0\le\theta,\Theta\le\pi$ at real parameters. Since $L^2=\Xi/\Delta_\theta$, the $x^{-2}$-rescaled tangential metric tends to~\eqref{eq:ksw-complex-boundary-metric}. The angular dependence of $R$ mixes radial and polar directions. A sufficient bound for all degrees is
\begin{equation}
    \sigma\,\Real g+\Imag g\succ0,\qquad
    \sigma\,\Real g-\Imag g\succ0,\qquad 0<\sigma<1 ,
    \label{eq:ksw-sector-certificate}
\end{equation}
    in a real frame. Then $\Real g\succ0$ and a real congruence gives entries $1+i\lambda_\mu$ with $|\lambda_\mu|<\sigma$. Hence $\sum_\mu|\arg(1+i\lambda_\mu)|<4\arctan\sigma<\pi$. Table~\ref{tab:ksw-global-certificates} bounds the metric phase sum throughout the exterior, including the bolt, axes and conformal boundary. Interval bounds in App.~\ref{app:ksw-fisher-numerics} establish positivity in~\eqref{eq:ksw-sector-certificate}.
\begin{table}[tbp]
    \centering
    \begin{tabular}{c c c c}
        Saddle & $T=|\beta|^{-1}$ & $\sigma$ & Upper bound on the phase sum \\ \hline
        cold small & $0.000625$ & $0.75$ & $2.574005$ \\
        small near the Stokes wall & $0.25930960$ & $0.75$ & $2.574005$ \\
        large near the Stokes wall & $0.25930960$ & $0.90$ & $2.931261$
    \end{tabular}
    \caption{KSW bounds on the exterior Sec.~\eqref{eq:ksw-global-pullback} at $(j,e)=(0.0003,0.1)$ and $\delta=0.02$. The last two rows use the numerical Stokes temperature, shown rounded. Phase bounds are $4\arctan\sigma$, rounded upwards.}
    \label{tab:ksw-global-certificates}
\end{table}

\paragraph{Stokes jump between allowable saddle metrics.} \label{sec:ksw-slow-stokes}
    At $\delta=0.02$ a descending flow connects $A$ to $B$ at $T_{\rm St}\simeq0.25930960$. Just above and below the wall, $(n_A,n_B)$ equals $(1,1)$ and $(1,0)$, respectively. All other saddle coefficients vanish on both sides. As $B$ ceases to contribute, both metrics remain allowable on the same exterior section throughout the interval of half-width $10^{-5}$ about the numerical wall temperature (App.~\ref{app:ksw-fisher-numerics}). At $T=0.000625$ only $A$ contributes, with $n_A=+1$. At $G=0.001$ its thimble and the endpoint chain reproduce the real contour integral to a relative error of $5.6\times10^{-8}$.

\subsubsection{Uniform allowability near extremality} \label{sec:ksw-uniform-cold}
    For $r_0^2>|a_0|$ and fixed $\delta_{\max}<\pi/2$, the exterior Sec.~\eqref{eq:ksw-global-pullback} on the smooth fixed-charge branch is allowable for all $|\delta|\le\delta_{\max}$ and $0<T<T_*$, where $T_*$ depends on the extremal data and sector. The extremal generator is strictly timelike away from the horizon. At fixed $x/T$ the positive near-horizon form bounds match the exterior bounds in the overlap (App.~\ref{app:ksw-fisher-numerics}). At $r_0^2=|a_0|$ the strict boundary margin vanishes.

\subsection{Off-shell lifts and smooth entropy contours} \label{sec:ksw-contour-lifts}
    We test the KSW condition on the four-dimensional off-shell metrics along the JT contours near extremality. On the real entropy contour, we determine when a smooth cap at the trial horizon yields an allowable metric.

\subsubsection{Punctured JT lifts}
    Along the JT curves of Sec.~\ref{sec:jt-thimble-limit}, vary $\rho_+\ne0$ at fixed $\widehat\beta$. For $\rho=\rho_+\cosh s$, $\vartheta=2\pi\widehat\tau/\widehat\beta$, real corotating angle $\psi$ and $\alpha=\widehat\beta\rho_+/(2\pi)$, the time--angle block is
\begin{equation}
    \alpha^2 N_s^2\dd\vartheta^2+
    B(\dd\psi-i\alpha v_s\dd\vartheta)^2,\qquad
    N_s^2=\frac{\Sigma_0}{V_0}\sinh^2s,\qquad v_s=k(\cosh s-1),
    \label{eq:ksw-offshell-jt-block}
\end{equation}
    with $B$ from~\eqref{eq:ksw-throat-block}. For $s>0$ the volume density is $\alpha$ times its positive value at $\alpha=1$. The volume-weighted inverse has an imaginary mixed entry. Its diagonal real parts are positive multiples of $\Real(\alpha^{-1})N_s^{-2}$ and $\Real(\alpha)(B^{-1}-v_s^2N_s^{-2})$. Scalars and area forms require $\Real\alpha>0$. Including the positive spectator directions gives
\begin{equation}
    \Real\alpha>0,\qquad
    \gamma_0\frac{\cosh s-1}{\cosh s+1}<1 .
    \label{eq:ksw-offshell-jt-bound}
\end{equation}
    For $\gamma_0>1$ the angular bound fails beyond~\eqref{eq:ksw-throat-failure}. On the descending line $z=b^{-1}+b^{-1/2}\ell$, with $\alpha=bz$ and $b=e^{i\delta}$, volume positivity requires $1+\ell\cos(\delta/2)>0$. On the endpoint lift $\alpha=1-\sqrt{1+2bt}$ has negative real part for $t>0$ even when $\gamma_0<1$. The chart degenerates at $t=0$. Reversing the square root at a punctured metric changes the volume branch continued from the smooth saddle. For a spectral criterion see Ref.~\cite{Caminiti:2026efx}.

\subsubsection{Smooth caps of the entropy contour} \label{sec:ksw-smooth-caps}
    A real outer horizon with $r^2>|a|$ admits a smooth allowable cap. In a $2\pi$-periodic time angle the smooth reference metric is
\begin{equation}
    g_H=h_{AB}\dd x^A\dd x^B+N_H^2\dd\vartheta^2
    +B(\dd\psi-i v_H\dd\vartheta)^2 .
    \label{eq:ksw-cap-reference}
\end{equation}
    Here $h$ is real positive and $N_H,v_H$ include $\beta_H(u)$. Off the bolt and axes $B>0$ and $N_H^2>Bv_H^2$ by~\eqref{eq:ksw-real-radial}. For $e\ne0$, $|j|\le j_\partial(e)$, this holds throughout the exterior for all $u>u_0$ since $r^2$ increases and $|a|$ is nonincreasing. At $|j|=j_\partial$ only the extremal boundary saturates.

    For $\Real\beta>0$ set $\alpha(u)=\beta/\beta_H(u)$. In the real coordinate $x$ of~\eqref{eq:ksw-global-pullback} choose a smooth $0\le\chi_\eta(x)\le1$, zero near the bolt and one outside a tube whose proper radius tends to zero with $\eta$. Set
\begin{equation}
    \begin{gathered}
        \alpha_\eta=1+(\alpha-1)\chi_\eta,\qquad
        \Real \alpha_\eta=(1-\chi_\eta)+\chi_\eta\Real\alpha>0,\\
        g_{\eta,u}=h_{AB}\dd x^A\dd x^B+
        \alpha_\eta^2N_H^2\dd\vartheta^2
        +B(\dd\psi-i\alpha_\eta v_H\dd\vartheta)^2 .
    \end{gathered}
    \label{eq:ksw-smooth-cap}
\end{equation}
    A parameter-independent cutoff preserves local analyticity on the chosen sheet. The metric is smooth near the bolt, with period $\beta$ and the prescribed angular twist outside the tube. Interpolating the regular gauge potential to its exterior form preserves asymptotic flux. On Killing one-forms the real quadratic form has diagonal entries equal to positive multiples of $\Real(\alpha_\eta^{-1})N_H^{-2}$ and $\Real(\alpha_\eta)(B^{-1}-v_H^2N_H^{-2})$. These real parts also control degrees zero and two. With the positive metric on the orbit space, \eqref{eq:ksw-cap-reference}~and~\eqref{eq:ksw-smooth-cap} imply positivity in every degree for $u>u_0$, $\eta>0$. At fixed $u>u_0$ the shrinking cap gives integrated normal curvature $4\pi(1-\alpha)$~\cite{Fursaev:1995ef}. The corotating shift and gauge component along the contracting circle vanish quadratically in proper radius. Only the entropy defect of Sec.~\ref{sec:canonical-cone} survives, giving the limiting action $\beta E(u)-S(u)$. Such caps cover the open entropy contour for $e\ne0$, $|j|\le j_\partial(e)$ and individual horizons with $r^2>|a|$ at larger $|j|$. A gravitational integral still requires a cycle and measure controlling the cap limit at $u_0$ and large $u$.

\section{Fisher zeros and the cold endpoint limit} \label{sec:fisher}
    Near coexistence the two black hole contributions cancel at Fisher zeros in the complex $\beta$ plane~\cite{Fischer:1965rna}. At fixed $G$ the extremal endpoint excludes zeros sufficiently far along each ray in $\Real\beta>0$.

\subsection{Fisher zeros at coexistence}
    For $G>0$ and fixed real $(j,e)$, the flat entropy measure of~\eqref{eq:canonical-entropy-integral} gives on the positive-energy sheet
\begin{equation}
    Z(\beta;G,j,e)=\frac{\pi}{G}\int_{u_0}^{\infty}\dd u\,
    \exp\!\left[\frac{\pi u-\beta w(u)}{G}\right],
    \qquad \Real\beta>0.
    \label{eq:fisher-defined-integral}
\end{equation}
    Since $w(u)\sim u^{3/2}/2$, \eqref{eq:fisher-defined-integral} and its $\beta$ derivatives converge locally uniformly for $\Real\beta>0$. There $Z$ is holomorphic with $Z(\bar\beta)=\overline{Z(\beta)}$. The integrand is positive for real $\beta>0$, so zeros occur in conjugate pairs off the real axis.

\subsubsection{Expansion about the coexisting saddles}
    At $\beta_c=T_{\rm eq}^{-1}$, $W(u;\beta_c)=\pi u-\beta_c w(u)$ has two isolated, nondegenerate global maxima of height $W_c$ at $u_A<u_B$. As in finite-volume first-order transitions~\cite{Lee:2008ug,Biskup_2004}, their relative weights determine the zeros near coexistence. Write
\begin{equation}
    w_i=w(u_i),\qquad c_i=[-W''(u_i;\beta_c)]^{-1/2},\qquad
    \Delta w=w_B-w_A>0,\qquad i=A,B.
    \label{eq:fisher-coexistence-data}
\end{equation}
    For $\beta=\beta_c+G\xi$ the integrand is $e^{W(u;\beta_c)/G} e^{-\xi w(u)}$. Outside fixed neighbourhoods of $u_A,u_B$, the height gap and large-$u$ damping suppress the remainder exponentially, uniformly on compact $\xi$ sets. Gaussian integration gives
\begin{equation}
    \frac{G\,e^{-W_c/G}}{\pi\sqrt{2\pi G}}Z(\beta_c+G\xi)
    =c_Ae^{-\xi w_A}+c_Be^{-\xi w_B}+O(G).
    \label{eq:fisher-two-phase-limit}
\end{equation}
    At a zero $\xi_n$ of the leading sum $P(\xi)$, the two terms have equal moduli and opposite phases, with $P'(\xi_n)=\Delta w\,c_Ae^{-\xi_n w_A}\ne0$. For small $G$, Rouch\'e's theorem gives one simple zero within $O(G)$ of each fixed $\xi_n$. In the upper half-plane,
\begin{equation}
    \beta_n=\beta_c+
    \frac{G}{\Delta w}\left[\log\frac{c_B}{c_A}+i(2n+1)\pi\right]
    +O(G^2),
    \label{eq:fisher-coexistence-zeros}
\end{equation}
    for fixed $n=0,1,2,\ldots$. We order the zeros by increasing imaginary part, starting with $n=0$ nearest the real axis. Gaussian prefactors set the leading real displacement. The latent heat $E_B-E_A=\Delta w/G$ fixes the imaginary spacing $2\pi G/\Delta w+O(G^2)$.

    For the first correction we expand $W$ and the amplitude $e^{-\xi w(u)}$ at each saddle. With $H_i=-W''_i>0$ and $D_{ki}=W^{(k)}_i$ at $(u_i,\beta_c)$, the Gaussian moments give
\begin{equation}
    \mathcal L_i(\xi)=\frac{D_{4i}}{8H_i^2}
    +\frac{5D_{3i}^2}{24H_i^3}
    -\xi\left(\frac{w_i''}{2H_i}+\frac{w_i'D_{3i}}{2H_i^2}\right)
    +\frac{\xi^2(w_i')^2}{2H_i},
    \label{eq:fisher-first-correction}
\end{equation}
    so each saddle contribution acquires a factor $1+G\mathcal L_i(\xi)+O(G^2)$. Setting $\xi=\xi_n+G\eta_n$ and using $P'(\xi_n)$ gives
\begin{equation}
    \beta_n=\beta_c+G\xi_n+G^2\eta_n+O(G^3),\qquad
    \eta_n=\frac{\mathcal L_B(\xi_n)-\mathcal L_A(\xi_n)}{\Delta w}.
    \label{eq:fisher-corrected-zeros}
\end{equation}
    This expansion holds at fixed $n$. For $(j,e)=(0.01,0.1)$,
\begin{equation}
    \begin{gathered}
        \beta_c=3.620932578715,
        \qquad u_A=0.04897743382,\quad u_B=0.45655066079,\\
        \Delta w=0.35361858521,\qquad c_B/c_A=5.64539326724,\\
        \frac{\beta_n-\beta_c}{G}
        =4.89465185+i\,8.88412766(2n+1)+O(G).
    \end{gathered}
    \label{eq:fisher-benchmark-asymptotics}
\end{equation}
    The physical charges $(J,Q)=(j/G,e/G)$ are fixed in each integral but vary with $G$ at fixed $(j,e)$.

\subsubsection{Numerical zeros and thimble cancellation}
    To follow the zeros away from weak coupling, we normalize $Z$ at the small coexistence saddle. Holding $(u_A,w_A)$ fixed gives
\begin{equation}
    \begin{split}
        F(\beta)&=\frac{G}{\pi}e^{-(\pi u_A-\beta w_A)/G}Z(\beta)
        =\int_{u_0}^{\infty}\dd u\,e^{[\pi(u-u_A)-\beta(w-w_A)]/G},\\
        F'(\beta)&=-\frac1G\int_{u_0}^{\infty}\dd u\,(w-w_A)
        e^{[\pi(u-u_A)-\beta(w-w_A)]/G}.
    \end{split}
    \label{eq:fisher-normalized-integral}
\end{equation}
    The prefactor relating $F$ and $Z$ never vanishes. Starting from~\eqref{eq:fisher-coexistence-zeros} at $G=0.00025$, we track the $n=0,1,2$ roots through the four $G$ values in table~\ref{tab:fisher-zeros}. At each $G$ the full integral has one simple zero in each of three disjoint disks of radius $10^{-4}$ (App.~\ref{app:fisher-disks}).
\begin{table}[tbp]
    \centering
    \begin{tabular}{c c c}
        $G$ & $\Real\beta_0$ & $\Imag\beta_0$ \\ \hline
        $0.00025$ & $3.62214856496$ & $0.002235851467$ \\
        $0.00050$ & $3.62334819316$ & $0.004502339441$ \\
        $0.00100$ & $3.62569110703$ & $0.009134327899$ \\
        $0.00200$ & $3.63007018560$ & $0.018871434858$
    \end{tabular}
    \caption{First upper-half-plane zero ($n=0$) of the coexistence sequence~\eqref{eq:fisher-coexistence-zeros} at $(j,e)=(0.01,0.1)$ from quadrature of the full reduced integral.}
    \label{tab:fisher-zeros}
\end{table}
\begin{figure}[tbp]
    \centering
    \includegraphics[width=\textwidth]{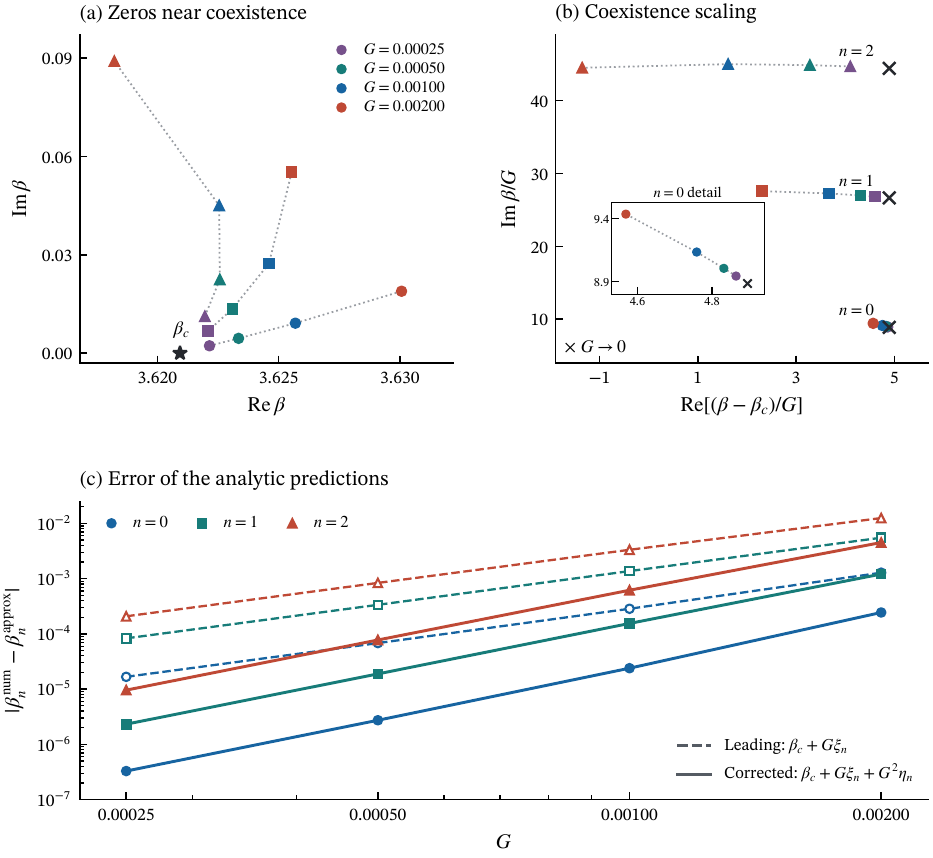}
    \caption{Fisher zeros at $(j,e)=(0.01,0.1)$ with a flat entropy measure.  (a) Upper-half-plane zeros approach real coexistence (star) as $G$  decreases. (b) The scaled zeros $(\beta_n-\beta_c)/G$ approach distinct  limits $\xi_n$ (crosses). The inset magnifies the $n=0$ sequence. In  (a,b) colours distinguish $G$. Circles, squares and triangles denote  $n=0,1,2$, respectively. Dotted lines join zeros of equal index. (c) Absolute errors in the leading~\eqref{eq:fisher-coexistence-zeros} and corrected~\eqref{eq:fisher-corrected-zeros} predictions. Colours distinguish $n$.}
    \label{fig:canonical-fisher}
\end{figure}
    The $G^2$ correction improves all twelve predictions (Fig.~\ref{fig:canonical-fisher}(c)). At $n=0$, $G=0.00025$, the error falls from $1.67\times10^{-5}$ to $3.28\times10^{-7}$. Deviations are greatest at the largest $n$ and $G$. At coexistence $W_c-W(u_0)=0.02468973931$, so the extremal endpoint is exponentially suppressed as $G\to0$. At $G=0.001$ the $n=0$ zero lies at $\arg\beta_0=0.00251933$, off the cooling ray $\arg\beta=0.02$ of Sec.~\ref{sec:canonical-cooling}. Only $A$ and $B$ have nonzero intersection numbers, $n_A=n_B=1$. Their contributions cancel to numerical accuracy. Including the endpoint chain of relative magnitude $|Z_{\Gamma_0}/Z_A|\simeq3.55\times10^{-13}$ gives a residual $|Z_A+Z_B+Z_{\Gamma_0}|/(|Z_A|+|Z_B|+|Z_{\Gamma_0}|)$ below $5\times10^{-10}$. App.~\ref{sec:fisher-slices} compares $\Real\beta_{0}$ with the heat-capacity peak along paths varying $J$ through the same coexistence point.

\subsection{A zero-free near-extremal regime}
    At fixed $(j,e)\ne(0,0)$ assume a regular finite-area endpoint and a flat entropy measure. For $\Real\beta>0$ the principal root $z=\sqrt{2\pi^2 C/\beta}$ satisfies $\Real z>0$ and $\Real(z^2)>0$. Horizontal integration gives
\begin{equation}
    \operatorname{erfc}z=\frac{2e^{-z^2}}{\sqrt\pi}
    \int_0^\infty\dd t\,e^{-t^2-2zt},\qquad
    |\operatorname{erfc}z|
    \le\frac{2e^{-\Real(z^2)}}{\sqrt\pi}
    \int_0^\infty\dd t\,e^{-t^2-2t\Real z}<1.
    \label{eq:fisher-erfc-bound}
\end{equation}
    Hence $|\operatorname{erfc}(-z)|=|2-\operatorname{erfc}z|>1$. Since the remaining factors in~\eqref{eq:endpoint-erfc} are nonzero, the flat-measure JT half-line integral, including the endpoint chain, is zero-free throughout $\Real\beta>0$. The quantum Schwarzian uses a different measure~\cite{Stanford:2017thb}. For the full integral fix $G>0$ and take $|\beta|\to\infty$ in $|\arg\beta|\le\pi/2-\eta$, $0<\eta<\pi/2$. Since energy increases along the outer branch, we integrate over $t=E-E_0$. Near the endpoint, \eqref{eq:endpoint-action} gives
\begin{equation}
    e^{S-S_0}\frac{\dd S}{\dd t}
    =\pi\sqrt{2C}\,t^{-1/2}+O(1).
\end{equation}
    For fixed $t_*>0$, $\Real\beta\ge|\beta|\sin\eta$ and $S=O(t^{2/3})$ at infinity suppress $t\ge t_*$ exponentially. The bounded remainder contributes $O(|\beta|^{-1})$. The leading term gives the principal square root,
\begin{equation}
    e^{\beta E_0-S_0}Z(\beta)
    =\sqrt{\frac{2\pi^3C}{\beta}}
    \left[1+O(|\beta|^{-1/2})\right].
    \label{eq:fisher-cold-asymptotics}
\end{equation}
    The error vanishes uniformly in each closed sector. Hence $Z$ is zero-free there, including along $\arg\beta=0.02$, for $|\beta|$ above a threshold depending on $G$, the charges and $\eta$. In the joint limit take $G\to0$ at fixed $(j,e)$ with $b=G\beta$ in a compact set $K\subset\{\Real b>0\}$. For $u=u_0+Gv$, $\kappa=w''(u_0)>0$ and small $Gv$, the subtracted exponent is $\pi v-b\kappa v^2/2+O_K(Gv^3)$. By the quadratic lower bound on $w-w_0$, the exponential weights then differ by at most $C_KGv^3 e^{\pi v-c_Kv^2}$ with $C_K,c_K>0$. Outside this neighbourhood the energy gap and large-$u$ growth suppress the tail. Thus
\begin{equation}
    e^{\beta E_0-S_0}Z(b/G;G,j,e)
    =\pi\int_0^\infty\dd v\,
    e^{\pi v-b\kappa v^2/2}+O(G),
    \label{eq:fisher-joint-jt-limit}
\end{equation}
    uniformly on $K$. Since $C/\beta=1/(4\kappa b)$, \eqref{eq:fisher-erfc-bound} bounds the limiting modulus away from zero on $K$. Hence for sufficiently small $G$ the full integral has no zeros at $\beta=b/G$ with $b\in K$.

\section{Discussion} \label{sec:discussion}
    On cooling at $(GJ,GQ)=(0.01,0.1)$ and $\arg\beta=0.02$, the small black hole $A$ becomes dominant above the lower real spinodal. The large black hole $B$ contributes below it until a descending flow connects $A$ to $B$ at $T=|\beta|^{-1}\simeq0.25985$. Below this Stokes wall $B$ remains a complex stationary point with zero intersection number. The thimble through $A$ represents the sum of both thimbles above the wall. The extremal endpoint chain completes the contour on both sides~\eqref{eq:cooling-contour-decomposition}. Near extremality the off-shell matching~\eqref{eq:offshell-action-matching} fixes the local flow through $A$. At fixed phase both upward and descending arms approach the JT curves on bounded intervals of rescaled action distance. The connection to $B$ requires the full fixed-charge action outside the throat.

    At fixed $G$ the entropy gap to the endpoint eventually falls below the Gaussian width of $A$. The lower limit then enters at leading order, giving $e^{\beta E_0-S_0}Z\propto\beta^{-1/2}$ for a flat measure. The uniform estimate~\eqref{eq:fisher-cold-asymptotics} excludes Fisher zeros for sufficiently large $|\beta|$ in each closed angular sector inside $\Real\beta>0$. Near real coexistence the endpoint is exponentially suppressed as $G\to0$ at fixed $(GJ,GQ)$. The contributions of $A$ and $B$ cancel at Fisher zeros. For fixed $n$ the latent heat $E_B-E_A=\Delta w/G$ sets their leading imaginary spacing $2\pi G/\Delta w$. A smooth, bounded, positive, $G$-independent weight $\mu(u)$ replaces $c_i$ by $\mu(u_i)c_i$ in~\eqref{eq:fisher-two-phase-limit}. Thus $\mu(u_B)/\mu(u_A)$ shifts only the real parts at this order. The zeros depend on relative saddle weights, independently of the thimble basis.

    Metric allowability alone does not determine saddle contributions. At $GJ=0.01$ and $GQ=0.1$ the near-extremal saddle $A$ contributes despite a KSW violation at the AdS boundary. At $GJ=0.0003$ and the same charge, both metrics remain allowable on the real exterior Sec.~\eqref{eq:ksw-global-pullback} throughout an interval containing the Stokes wall, even as $n_B$ vanishes.

    A gravitational interpretation requires off-shell metrics and a measure on the integration cycle. Along the JT lift from the endpoint, the volume density has negative real part on the branch continued from the smooth saddle. For the charges in Sec.~\ref{sec:ksw-smooth-caps}, smooth caps give allowable metrics throughout the open real entropy contour. Using the caps in the gravitational integral would require control of their limit near extremality and at large entropy. Four-dimensional tensor fluctuations give a logarithmic temperature correction at one loop~\cite{Maulik:2024dwq}. Near the BPS limit a supersymmetric Schwarzian describes fluctuations in a mixed ensemble~\cite{Heydeman:2024ezi}. Deriving the fixed-$(J,Q)$ measure would determine the quantum weight of the extremal endpoint and the relative weights of $A$ and $B$ at coexistence.

\section*{Acknowledgements}
    BHL is supported by the National Research Foundation of Korea (NRF) under grants RS-2020-NR049598, RS-2024-00339204 and RS-2026-25473640, and by the Overseas Visiting Fellow Program of Shanghai University. BHL thanks the Asia Pacific Center for Theoretical Physics (APCTP) and the Korea Institute for Advanced Study (KIAS) for their hospitality during visits devoted in part to this work. HL is supported by the Basic Science Research Program through the NRF, funded by the Ministry of Education (NRF-2022R1I1A2063176), and by the Dongguk University Research Fund of 2026. ST thanks the Center for Quantum Spacetime (CQUeST), Sogang University, for supporting this work.

    \noindent\underline{Use of AI-assisted tools.}\quad The authors performed most of this work and take full responsibility for the manuscript. OpenAI's ChatGPT (Astra 6.2) assisted with cross-checking selected numerical calculations, language editing and consistency checks of the \LaTeX{} source.

\appendix
\section{Throat geometry and the smooth Euclidean action} \label{app:geometry}
    With $\hbar=c=k_B=1$, $\Lambda=-3/\ell^2$ and $G=G_4/\ell^2$, we measure $(R,r,a,m,q,\beta)$ in units of the AdS radius $\ell$. Here $r=r_+$ and $\Delta_{R,\phys}=\ell^2\Delta_R$. The Maxwell normalization~\eqref{eq:four-dimensional-dirichlet} gives $(E,Q,\Omega,T_H)=\ell(E_{\phys},Q_{\phys},\Omega_{\phys},T_{H,\phys})$. $S$, $J$ and $\Phi$ are dimensionless.

\paragraph{Metric and gauge field in the corotating throat.} \label{app:oneforms}
    At fixed $J,Q$ the leading shifts in $(a,q)$ are $O(\epsilon^2)$. In corotating coordinates~\eqref{eq:near-horizon-scaling} with $R=r_0+\epsilon\rho$, the Killing one-forms of~\eqref{eq:kn-metric} become
\begin{align}
    \dd t-\frac{a\sin^2\theta}{\Xi}\dd\varphi
    &=\frac{\Sigma_0}{\epsilon V_0}\dd\widehat t
    -\frac{a_0\sin^2\theta}{\Xi_0}\dd\widehat\varphi+O(\epsilon),\nonumber\\
    a\dd t-\frac{R^2+a^2}{\Xi}\dd\varphi
    &=-\frac{A_0}{\Xi_0}
    \bigl(\dd\widehat\varphi+k\rho\dd\widehat t\bigr)+O(\epsilon),\qquad
    k=\frac{2a_0r_0\Xi_0}{V_0A_0}.
    \label{eq:limiting-oneforms}
\end{align}
    By~\eqref{eq:near-extremal-delta} the first square contributes $-(\Sigma_0/V_0)(\rho^2-\rho_h^2)\dd\widehat t^2$ at fixed $\rho>\rho_h$. In the second one-form the $\epsilon^{-1}$ terms cancel. Varying $R^2+a^2$ to first order gives the connection $k\rho\,\dd\widehat t$ in~\eqref{eq:near-horizon-metric}.

    At $r_+=r_0+\epsilon\rho_h+O(\epsilon^2)$,
\begin{equation}
    \Phi_H-\Phi_0
    =-\epsilon\rho_h\,\frac{q_0(r_0^2-a_0^2)}{A_0^2}+O(\epsilon^2).
\end{equation}
    In the horizon-regular gauge $\mathsf A^{\rm reg}=\mathsf A+\Phi_H\dd t$, $\Phi_0\dd t$ cancels the leading term of~\eqref{eq:gauge}. Since $\dd t=A_0\,\dd\widehat t/(\epsilon V_0)$, $(\Phi_H-\Phi_0)\dd t$ remains finite, giving
\begin{equation}
    \begin{gathered}
        \mathsf A_{\mathrm{NH}}=
        p_0(\theta)\left(\dd\widehat\varphi+k\rho\dd\widehat t\right)
        +e_0(\rho-\rho_h)\dd\widehat t,\\
        p_0(\theta)=\frac{q_0r_0a_0\sin^2\theta}{\Sigma_0\Xi_0},\qquad
        e_0=\frac{q_0(r_0^2-a_0^2)}{V_0A_0}.
    \end{gathered}
    \label{eq:near-horizon-gauge}
\end{equation}
    Continuing $\widehat t=-i\widehat\tau$ at fixed $\psi=\widehat\varphi+k\rho_h\widehat t$ along the thermal circle gives
\begin{equation}
    \mathsf A_{\mathrm{NH},E}
    =p_0(\theta)\dd\psi
    -i[kp_0(\theta)+e_0](\rho-\rho_h)\dd\widehat\tau.
    \label{eq:throat-corotating-gauge}
\end{equation}
    Here $kp_0+e_0=q_0(r_0^2-a_0^2\cos^2\theta)/(V_0\Sigma_0)$. For $\rho_h>0$ the thermal component vanishes quadratically in proper distance from the bolt, as smoothness requires.

\paragraph{Angular area and the JT dilaton.} \label{app:area-dilaton}
    At fixed $(t,R)$ the induced metric gives
\begin{equation}
    X_{\mathrm{area}}(R)=\frac{\mathcal A(R)}{4\pi}
    =\frac{1}{2\Xi}\int_0^\pi\dd\theta\,\sin\theta\,
    \sqrt{(R^2+a^2)^2-\frac{a^2\Delta_R\sin^2\theta}{\Delta_\theta}} .
    \label{eq:angular-area-integral}
\end{equation}
    Since $\Delta_R(r_+)=0$, $X_{\mathrm{area}}(r_+)=(r_+^2+a^2)/\Xi$ exactly. For bounded $\rho$, $\Delta_R=O(\epsilon^2)$ and $\Delta_\theta>0$, so the positive root gives
\begin{equation}
    X_{\mathrm{area}}(r_0+\epsilon\rho)
    =\frac{A_0}{\Xi_0}+\epsilon\frac{2r_0\rho}{\Xi_0}+O(\epsilon^2).
\end{equation}
    The linear term fixes the JT dilaton slope in~\eqref{eq:throat-area-dilaton}. We checked the expansion on two rotating charged families (both signs of spin and charge), one static charged family and one uncharged rotating family, all satisfying~\eqref{eq:exact-fixed-charge-family}. For $\rho_h=0.8$ and $\epsilon=0.02/2^k$ ($k=0,1,2,3$), we evaluated the fields at $\rho=1.1,1.6$ and $\theta=0.2,0.9,2.2$. Nonzero deviations of the metric, gauge field, rescaled temperature and $(r_\pm-r_0)/\epsilon$ from their limits scaled linearly in $\epsilon$. Subtracting the linear area term left an $O(\epsilon^2)$ residual. After quadratic subtraction the residuals in $(a,q,GE)$ scaled as $\epsilon^4$.

\paragraph{Renormalized action of a smooth black hole.} \label{app:smooth-action-check}
    With period $\beta_H$, radial cutoff $R_c$ and outward unit normal, the Dirichlet action includes the intrinsic counterterm (in physical~units)~\cite{Balasubramanian:1999re}
\begin{equation}
    \CT=\frac{1}{8\pi G_4}\int_{\partial\mathcal M}\dd^3x\sqrt h
    \left(\frac{2}{\ell}+\frac{\ell}{2}\mathcal R[h]\right).
    \label{eq:covariant-action}
\end{equation}
    The thermal AdS action vanishes by convention. For $\ell=1$ the traced Einstein equation gives $\mathcal R_4=-12$. Omitting $\sin\theta/(8\pi G\Xi)$ per $\dd\tau\,\dd\theta\,\dd\varphi$, we integrate the gravitational bulk term over $[r,R_c]$,
\begin{equation}
    B_{\rm bulk}=R_c^3+3a^2 c_\theta^2 R_c-r^3-3a^2 c_\theta^2 r,
    \qquad c_\theta=\cos\theta .
\end{equation}
    At $R_c$ the induced volume density and extrinsic curvature obey
\begin{equation}
    \sqrt h=\frac{\sin\theta}{\Xi}\sqrt{\Sigma\Delta_R},\qquad
    \sqrt h\,K=\frac{\sin\theta}{\Xi}
    \left(\frac{\Delta'_R}{2}+\frac{R\Delta_R}{\Sigma}\right)_{R_c}.
\end{equation}
    In the nonrotating frame the Lorentzian conformal boundary metric is
\begin{equation}
    -\frac{\Delta_\theta}{\Xi}\dd t^2
    +\frac{\dd\theta^2}{\Delta_\theta}
    +\frac{\sin^2\theta}{\Xi}\dd\varphi_{\rm nr}^2 .
\end{equation}
    Its scalar curvature is $2\Delta_\theta-\partial_\theta^2\Delta_\theta-2\cot\theta\,\partial_\theta\Delta_\theta$. Euclidean continuation yields \mbox{$\mathcal R[h]=(2+2a^2-10a^2c_\theta^2)/R_c^2+O(R_c^{-4})$} and hence
\begin{equation}
    B_{\rm GH}+B_{\rm ct}=-R_c^3-3a^2c_\theta^2R_c+m+O(R_c^{-1}) .
\end{equation}
    Divergences cancel pointwise in $\theta$. The finite gravitational density integrates to \mbox{$\beta_H(m-rA)/(2G\Xi)$}, with $A=r^2+a^2$. On shell the Maxwell equation gives $F_{\mu\nu}F^{\mu\nu}=2\nabla_\mu(\mathsf A_\nu F^{\mu\nu})$. The bolt term vanishes in the regular gauge. At infinity $\mathsf A_\tau=-i\Phi_H$ and the integrated Euclidean electric flux $-4\pi iGQ$ give the Maxwell term $-\beta_H\Phi_HQ/2$. Thus
\begin{equation}
    I_4^{D,\mathrm{smooth}}
    =\frac{\beta_H}{2G\Xi}(m-rA)-\frac{\beta_H}{2}\Phi_HQ .
    \label{eq:smooth-action-direct-check}
\end{equation}
    By~\eqref{eq:geometry-charges}--\eqref{eq:geometry-potentials} this equals $\beta_H(E-\Omega_HJ-\Phi_HQ)-S$. The Legendre transform to fixed $J,Q$ adds $\beta_H(\Omega_HJ+\Phi_HQ)$, giving $\beta_HE-S$.

\section{Canonical cycles, metric bounds and Fisher zeros} \label{app:canonical-roots}
    Upward crossings of the entropy contour select the contributing saddles (Sec.~\ref{sec:stokes}).

\paragraph{\underline{Saddles and integration cycles}.}
    At fixed $j,e$, write $W=\pi u-\beta w$ on~\eqref{eq:flow-energy-surface}, with $w^2=h(u)=\mathcal N_4(u)/(4u)$ and $h'=\mathcal P_4/(4u^2)$, where
\begin{align}
    \mathcal N_4(u)&=(u^2+u+e^2)^2+4j^2(1+u),\nonumber\\
    \mathcal P_4(u)&=3u^4+4u^3+(1+2e^2)u^2-e^4-4j^2 .
\end{align}
    For $\beta\ne0$, eliminating $w$ from $2\pi w=\beta h'$ gives
\begin{equation}
    \mathcal P_4(u)^2-\frac{16\pi^2}{\beta^2}u^3\mathcal N_4(u)=0.
    \label{eq:canonical-degree-eight}
\end{equation}
    For $u\ne0$ and $h(u)\ne0$ the unsquared equation fixes the sheet, $w=\beta h'(u)/(2\pi)$. Near a simple zero $u_b$ of $h$, the local coordinate $w$ gives $u-u_b=O(w^2)$. Thus $\dd u=0$, but $\dd W/\dd w=-\beta$ excludes a saddle. Multiple zeros require a stationarity test on each normalized branch. For real charges with $e^4+4j^2>0$, $\mathcal P_4$ increases on $u>0$ from $\mathcal P_4(0)<0$ to infinity, vanishing only at the extremal endpoint $u_0$. As $\beta^{-1}\to0$, \eqref{eq:canonical-degree-eight} reduces to $\mathcal P_4^2=0$. The two saddles projecting to $u_0$ have distinct limits $(u_0,\pm w_0)$ (Sec.~\ref{sec:near-extremal-saddle-match}). At $j=0$ the global coordinate $v$ gives $u=v^2$, $w=(v^4+v^2+e^2)/(2v)$. For $v\ne0$, stationarity of $W=\pi v^2-\beta w$ requires
\begin{equation}
    3\beta v^4-4\pi v^3+\beta v^2-\beta e^2=0 ,
\end{equation}
    even at $w=0$. If also $e=0$, $v=0$ is regular with $\dd W/\dd v=-\beta/2$.

\paragraph{Relative cycles and decay sectors.} \label{sec:canonical-numerics}
    For generic $j\ne0$, the double cover of the $u$-sphere branches at the four simple zeros of $\mathcal N_4$ and at $u=0,\infty$, giving genus $g=2$ by Riemann--Hurwitz. For $\beta\ne0$, a simple pole of $W$ over zero and a triple pole over infinity give $\deg W=4$ and total ramification $2g-2+2\deg W=10$. The triple pole contributes two, leaving eight finite critical points counted with multiplicity, as in~\eqref{eq:canonical-degree-eight}. Deleting both poles gives $X$ with $\operatorname{rank}H_1(X)=5$. Each order-$k$ pole has $k$ decay sectors for $e^{W/G}$. Relative to the four sectors the rank is $5+4-1=8$. The eight descending thimbles form a basis for simple saddles with distinct $\Imag W$. Admitting the extremal endpoint $(u_0,w_0)$ adds a ninth class, represented by the descending chain $\Gamma_0$ in~\eqref{eq:canonical-relative-cycle} if $\Imag W_0$ differs from every saddle phase. On the descending rays in Fig.~\ref{fig:canonical-cooling}(b), set $W=W_b-|\beta|L$, $u=(2L)^{2/3}v$. The normalized quartic~\eqref{eq:inverse-action-quartic} tends to $v(v^3-e^{-2i\delta})$, $\delta=\arg\beta$. For $L\ge10^4$ its modulus exceeds that of the remainder on each circle of radius $0.2$ about a limiting root. Rouch\'e's theorem gives one root per disk. The branch near $v=0$ reaches the simple pole with $u=O(L^{-2})$. The other three approach infinity along $\arg u\to(2\pi k-2\delta)/3$, $k=0,1,2$.

\paragraph{Oriented crossings and the contour integral.}
    From each candidate crossing~\eqref{eq:canonical-intersection} we lift the horizontal segment to $W_\sigma$ and locate its endpoint on the energy surface. The spacings of inverse roots and critical values set the maximum continuation step. Halving it preserves the signed counts. Independent integration of~\eqref{eq:regular-canonical-flow} at unit arclength speed recovers the crossings within $3\times10^{-11}$. Counting all eight saddles at $(j,e,\delta)=(0.01,0.1,0.02)$ gives $n_A=1$ for each of 214 values of $T$ in $0.245\le T\le0.32$. Table~\ref{tab:canonical-counts} gives the coefficients on both sides of the Stokes wall.
\begin{table}[tbp]
    \centering
    \begin{tabular}{c c c c}
        $T$ & $n_A$ & $n_B$ & $n_\sigma$ for the other six \\ \hline
        $0.25000$ & $1$ & $0$ & $0$ \\
        $0.26000$ & $1$ & $1$ & $0$ \\
        $0.27617$ & $1$ & $1$ & $0$ \\
        $0.31000$ & $1$ & $1$ & $0$
    \end{tabular}
    \caption{Thimble coefficients for the regulated  contour~\eqref{eq:canonical-relative-cycle} at  $(j,e,\delta)=(0.01,0.1,0.02)$. The endpoint contributes $\Gamma_0$.}
    \label{tab:canonical-counts}
\end{table}
    Along a lift the distance to a simple saddle scales as $\sqrt{|W-W_\sigma|}$. At both walls, $A\to B$ ($\delta=0.02$) and $B\to A$ ($\delta=0.001$), this distance falls roughly tenfold as the gap narrows from $10^{-7}$ to $10^{-9}$. Table~\ref{tab:throat-curve-errors} compares exact lifts of~\eqref{eq:inverse-action-quartic} with JT contours at 401 equally spaced action distances in $0\le t\le1.55$. We integrate $e^{W/G}\dd u$ over the physical half-line and $\Gamma_0+\sum_\sigma n_\sigma\mathcal J_\sigma$, using $\dd u/\dd W=2w/(2\pi w-\beta h')$ on each arm and the coordinate $\sqrt{W_\sigma-W}$ near simple saddles. At $(j,e,\delta)=(0.01,0.1,0.02)$ the relative discrepancy stays below $4\times10^{-10}$ for $G=0.01$ at the four temperatures in table~\ref{tab:canonical-counts} and below $9\times10^{-8}$ for $G=0.001$ at $T=0.25$, $0.025$, $0.0025$ and $0.000625$. For $(j,e)\simeq(0.30685764,1.13627643)$, $T=0.0005$, $\delta=0.02$ and $G=0.001$, it is below $4\times10^{-7}$.

\paragraph{\underline{KSW bounds on the exterior metric}.} \label{app:ksw-fisher-numerics}
    At $(j,e,\delta)=(0.01,0.1,0.02)$ we evaluate the boundary KSW ratio (Sec.~\ref{sec:ksw}) from $T=0.28$ down to $0.000625$ for $A$ and, wherever $n_B=1$, for $B$. At $(j,e,\delta)=(0.0003,0.1,0.02)$ we test the full exterior.

    To apply~\eqref{eq:ksw-sector-certificate}, we enclose each saddle in table~\ref{tab:ksw-global-certificates} on its energy sheet. Set $f=h'-2\pi w/\beta$. For $D$ fixed near the central value of $f'$, $u\mapsto u-f(u)/D$ contracts a square of half-width $10^{-22}$ in the complex $u$-plane into its interior. Equation~\eqref{eq:canonical-inverse-map} bounds the metric parameters of the unique enclosed root.

    On the Sec.~\eqref{eq:ksw-global-pullback} the horizon equation with $R=r+Lx$ gives
\begin{equation}
    \Delta_R=Lx\left[\frac{4\pi(r^2+a^2)}{\beta}
    +(1+a^2+6r^2)Lx+4r(Lx)^2+(Lx)^3\right].
    \label{eq:ksw-factored-radial}
\end{equation}
    The coordinates $y=x/(0.1+x)$ and $h_\theta=\sin^2\Theta$ span the unit square from the bolt ($y=0$) to the conformal boundary ($y=1$). For $t=1-y$, rescale the frame vectors by
\begin{equation}
    \left(\frac{t}{|c|\sqrt y},\frac{t}{\sin\Theta}\right)
    \quad\hbox{on }(\partial_\vartheta,\partial_\psi),\qquad
    \left(\frac{\sqrt y}{t},t\right)
    \quad\hbox{on }(\partial_x,\partial_\Theta).
    \label{eq:ksw-certificate-frame}
\end{equation}
    The time--azimuthal and radial--polar blocks of $\sigma\Real g\pm\Imag g$ extend to the edges in regular frames, Cartesian at the bolt and axes. We bisect the square until outward-rounded interval bounds give $M_{11},M_{22}>0$ and $|M_{12}|/\sqrt{M_{11}M_{22}}<1$ on every rectangle for both blocks $M$ and both signs, proving positivity throughout the exterior. For the cold small saddle, 31 rectangles bound the ratio by $0.870$. At the numerical Stokes temperature the bounds are $0.823$ for $A$ (16 rectangles) and $0.132$ for $B$ (119 rectangles). Direct metric evaluations at six radii and four angles agree with these bounds.

\paragraph{Continuation across the Stokes wall.}
    Throughout $|T-0.25930959726228003|\le10^{-5}$, boxes of half-width $10^{-4}$ enclose $A$ and $B$ with contraction factors below $0.098$ and $0.022$, respectively. These enclosures give the exterior KSW bound with 21 rectangles for $A$ and 301 for $B$. At fixed $\delta$, stationarity gives $\dd W_i/\dd T=e^{i\delta}w_i/T^2$. Across the interval $\Imag(W_A-W_B)$ changes sign with derivative in $[2.5377,2.5510]$. At its unique zero $\Real(W_A-W_B)\simeq0.12404144>0$, so any descending connection runs from $A$ to $B$. Along the lift from $A$, action gaps of $10^{-7}$ and $10^{-11}$ give distances to $B$ of $3.82\times10^{-4}$ and $3.82\times10^{-6}$, respectively, consistent with a simple saddle. Halving the continuation step preserves the oriented counts $(n_A,n_B)=(1,1)$ above and $(1,0)$ below the wall.

\paragraph{Uniformity in the cold limit.}
    Fix extremal data with $r_0^2>|a_0|$ and a sector $|\delta|\le\delta_{\max}<\pi/2$. On the smooth fixed-charge branch, $r-r_0=2\pi A_0Te^{-i\delta}/V_0+O(T^2)$ and $a-a_0=O(T^2)$. At fixed $x>0$ we recover the extremal exterior with time one-form multiplied by $\alpha=e^{i\delta}$, up to positive rescaling. There the Lorentzian extremal horizon generator is timelike, so $\Real\alpha=\Real(\alpha^{-1})=\cos\delta>0$ gives KSW positivity.

    For $x,T\to0$, set $Y=L_0(\Theta)x$ and $d_{\rm in}=4\pi A_0T/(V_0Y)$. The limit $d_{\rm in}\to0$ matches the exterior, while $d_{\rm in}\to\infty$ approaches the bolt. Positive frame rescalings give the limiting time, azimuthal and radial block
\begin{equation}
    g_{\rm in}=\alpha^2 f\,\dd v^2+
    (\dd\psi-i\alpha p\,\dd v)^2+f^{-1}\dd z^2,\qquad
    f=1+\frac{d_{\rm in}}{\alpha},\qquad
    0\le p^2\le\gamma_0<1 ,
    \label{eq:ksw-inner-uniform-block}
\end{equation}
    where $\dd v,\dd z$ are real frame one-forms and $p^2=4a_0^2r_0^2\Delta_{\theta0}\sin^2\theta/(V_0\Sigma_0^2)$. The polar direction is positive and the continued volume factor is $\alpha$. For $c_\delta=\cos\delta$ and $D_\delta=|\alpha+d_{\rm in}|^2$, the time--azimuthal block of the real volume-weighted inverse metric has first principal minor and determinant
\begin{equation}
    \frac{c_\delta+d_{\rm in}}{D_\delta},\qquad
    \frac{c_\delta[d_{\rm in}+c_\delta(1-p^2)]}{D_\delta}.
    \label{eq:ksw-inner-principal-minors}
\end{equation}
    The radial one-form coefficient is $c_\delta+d_{\rm in}$. Pairing the radial direction with time or azimuth gives the real two-form block $\operatorname{diag}(c_\delta,d_{\rm in}+c_\delta(1-p^2))$. The remaining factors are $c_\delta$ and $(c_\delta+d_{\rm in})/D_\delta$, so $c_\delta>0$ and $p^2<1$ ensure positivity in every degree. At the bolt, rescaling the time and radial frame vectors by $(1+d_{\rm in})^{-1/2}$ and $(1+d_{\rm in})^{1/2}$ gives limiting entries $\alpha,\alpha,1,1$ with phase sum $2|\delta|<\pi$. The coordinates $x/(1+x)$ and $x/(x+T)$ compactify the exterior and resolve the joint horizon limit. By~\eqref{eq:ksw-factored-radial} and $\Sigma_0>0$, the form matrices extend continuously in regular frames to the bolt, axes and conformal boundary. On the compact set of limiting points and phases the least eigenvalues have a positive minimum. Thus one $T_*>0$ suffices throughout the exterior and sector (Sec.~\ref{sec:ksw-uniform-cold}). At $r_0^2=|a_0|$ the boundary saturates the KSW bound.

\paragraph{\underline{Fisher zeros near coexistence}.} \label{app:fisher-disks}
    For each of the four $G$ values in Fig.~\ref{fig:canonical-fisher} (Sec.~\ref{sec:fisher}), we count zeros in three disjoint disks of radius $r=10^{-4}$ centred on the estimates for $n=0,1,2$ at $(j,e)=(0.01,0.1)$. At each unrounded centre $b$, two independent quadrature rules give $|F(b)/F'(b)|<2.7\times10^{-32}$. Shifting the reference point in~\eqref{eq:fisher-normalized-integral} rescales $F$ by a nonvanishing exponential. We use $(u_r,w_r)=(0.04897743382177688,\,0.14618552442302354)$. Write $\widetilde F=\int_{u_0}^\infty f\,\dd u$ with $f=e^E$, $d=w-w_r$ and $E(\beta,u)=[\pi(u-u_r)-\beta d]/G$. Taylor expansion about $b$ and Rouch\'e's theorem on $|\beta-b|=r$ give one simple zero inside if
\begin{equation}
    \begin{aligned}
        |\widetilde F(b)|+\tfrac12 r^2 M_2 &< r|\widetilde F'(b)|,\\
        M_2 &=\int_{u_0}^{\infty}\dd u\,\frac{d^2}{G^2}
        \exp\!\left[\Real E(b,u)+\frac{r|d|}{G}\right].
    \end{aligned}
    \label{eq:fisher-rouche-disk}
\end{equation}
    Since $|\widetilde F''|\le M_2$ on the disk, the left-hand side bounds $|\widetilde F(\beta)-\widetilde F'(b)(\beta-b)|$. We split the integrals at $U=16$, bracket the zero $u_0$ of the strictly increasing $h'$ to width $10^{-30}$ and bound the endpoint uncertainty separately. Below $U$ the midpoint error for $g$ is at most $(\Delta u)^3\sup|g''|/24$ per panel of width $\Delta u$. For $g=f$ and $g=\partial_\beta f$ we use
\begin{equation}
    \begin{split}
        \partial_u^2f&=[(E')^2+E'']f,\qquad
        E'=\frac{\pi-\beta w'}G,\quad E''=-\frac{\beta w''}G,\\
        \partial_u^2\partial_\beta f&=-\frac{f}{G}
        \left[w''+2w'E'+d\big((E')^2+E''\big)\right],
    \end{split}
    \label{eq:fisher-midpoint-bounds}
\end{equation}
    where primes denote $u$ derivatives. On the finite interval, 35-digit outward-rounded arithmetic encloses $M_2$ and bounds the midpoint errors per panel for $\widetilde F$ and $\widetilde F'$ by $2\times10^{-6}\Delta u/16$ and $10^{-3}\Delta u/16$, respectively. For $u\ge U$, $u^{3/2}/2\le w(u)\le u^2$ and $a\sqrt U\ge4\pi$, with $a=\Real b-r$, give
\begin{equation}
    |f|\leq e^{C-\lambda u},\qquad
    C=\frac{-\pi u_r+(\Real b+r)w_r}{G},\qquad
    \lambda=\frac{a\sqrt U}{4G}.
    \label{eq:fisher-tail-bound}
\end{equation}
    Multiplying by $(u^2+w_r)/G$ or its square bounds the tails of the first and second $\beta$ derivatives, respectively. The largest upper bound on the ratio in~\eqref{eq:fisher-rouche-disk} occurs at $G=0.00025$, $n=2$. There $|\widetilde F(b)|<8.33\times10^{-9}$, $|\widetilde F'(b)|>12.14$ and $M_2<32906$ give a ratio below $0.136$. Thus each of the twelve disks contains one simple zero. For $G=0.001$, $n=0$, direct thimble integration gives a relative cancellation residual below $5\times10^{-10}$ under refinement. Tables~\ref{tab:fisher-zeros} and~\ref{tab:fisher-disk-centres} list the rounded centres for $n=0$ and $n=1,2$, respectively.
\begin{table}[htbp]
    \centering
    \begin{tabular}{c c c}
        $G$ & $b_1$ & $b_2$ \\ \hline
        $0.00025$ & $3.62208505406+0.00670569189i$ & $3.62195847262+0.01116998572i$ \\
        $0.00050$ & $3.62308728820+0.01349106755i$ & $3.62257317321+0.02243346131i$ \\
        $0.00100$ & $3.62459873554+0.02725716239i$ & $3.62254859215+0.04500266506i$ \\
        $0.00200$ & $3.62553966985+0.05515951519i$ & $3.61822478456+0.08900529243i$
    \end{tabular}
    \caption{Rounded disk centres for upper-half-plane Fisher zeros $n=1,2$ at $(j,e)=(0.01,0.1)$. Each disk has radius $10^{-4}$.}
    \label{tab:fisher-disk-centres}
\end{table}

\paragraph{Dependence on the path through coexistence.} \label{sec:fisher-slices}
    At fixed $e=0.1$, take the path of slope $k$ through coexistence at $(\beta_c,j_c)$, with $j_c=0.01$,
\begin{equation}
    j=j_c+k(\beta-\beta_c),\qquad Z_k(\beta)=Z(\beta,j_c+k(\beta-\beta_c)).
    \label{eq:fisher-tilted-slice}
\end{equation}
    Continuing the extremal root $u_0(j)$, simple near $j_c$, and its energy sheet gives the contour $u=u_0(j)+x$, $x\ge0$. For small complex displacements it avoids branch points and retains exponential damping at infinity, so $Z_k$ is holomorphic near $\beta_c$. At each saddle, stationarity and the first law give $\dd W_i=-w_i\,\dd\beta-\beta\Omega_i\,\dd j$. Along the path at coexistence, $\dd(W_B-W_A)=-D_k\,\dd\beta$ with
\begin{equation}
    D_k=\Delta w+k\beta_c(\Omega_B-\Omega_A).
    \label{eq:fisher-directional-gap}
\end{equation}
    Here $\Delta w=w_B-w_A$ and $\Omega_i$ is the angular velocity of black hole $i$ at coexistence. For real $k$ with $D_k>0$, the two-saddle expansion gives the upper-half-plane zeros at fixed $n$,
\begin{equation}
    \beta_{n,k}=\beta_c+\frac{G}{D_k}
    \left[\log(c_B/c_A)+i(2n+1)\pi\right]+O(G^2),
    \label{eq:fisher-tilted-zeros}
\end{equation}
    with prefactors from~\eqref{eq:fisher-coexistence-data}. For $D_k<0$ the conjugate sequence lies in the upper half-plane. The leading spacing on transverse paths is $2\pi G/|D_k|$, with $D_0=\Delta w$ at fixed charges. Tangent paths ($D_k=0$) require the next term in the action difference.

\paragraph{Heat-capacity peaks on the real paths.}
    On each real path the canonical heat capacity is
\begin{equation}
    C_{\rm heat}(\beta,j)=\left.\beta^2\partial_\beta^2\log Z\right|_{j,e,G}
    =\frac{\beta^2}{G^2}\left(\langle w^2\rangle-\langle w\rangle^2\right).
    \label{eq:fisher-path-heat-capacity}
\end{equation}
    The derivative defining $C_{\rm heat}$ holds $j$ fixed. Along the path the peak satisfies $(\partial_\beta+k\partial_j)C_{\rm heat}=0$. For $\xi=(\beta-\beta_c)/G$ the large black hole carries a fraction $p_B=[1+(c_A/c_B)e^{D_k\xi}]^{-1}$ of the leading weight. The variance $(\Delta w)^2p_B(1-p_B)+O(G)$ peaks at equal weights to leading order. For $D_k\ne0$ this maximum is nondegenerate. The expansion of $G^2C_{\rm heat}$ holds through one $\xi$ derivative, so the peak shifts by $O(G)$ in $\xi$ and $\beta_{\rm peak}-\Real\beta_{0,k}=O(G^2)$.
\begin{table}[tbp]
    \centering
    \begin{tabular}{r c c c c}
        $k$ & $D_k$ & $\Real\beta_{0,k}$ & $\Imag\beta_{0,k}$ &
        $\beta_{\rm peak}$ \\ \hline
        $-0.01$ & $0.40435738$ & $3.62513837$ & $0.00796969$ & $3.62509519$ \\
        $0$     & $0.35361859$ & $3.62569111$ & $0.00913433$ & $3.62567159$ \\
        $+0.01$ & $0.30287979$ & $3.62640794$ & $0.01069501$ & $3.62643222$
    \end{tabular}
    \caption{First Fisher zero by direct quadrature on each complex  path~\eqref{eq:fisher-tilted-slice} and heat-capacity peak on its real  restriction at $G=0.001$ and $e=0.1$.}
    \label{tab:fisher-paths}
\end{table}
    The peak lies $1.95\times10^{-5}$ below $\Real\beta_{0,k}$ at $k=0$ and $2.43\times10^{-5}$ above it at $k=0.01$ (table~\ref{tab:fisher-paths}). Including the variation of $u_0(j)$, we verify that the derivative changes from positive to negative at each peak. A 64-step phase sum on $|\beta-\beta_{0,k}|=10^{-4}$ gives winding number $+1$ for each zero. For $k=0$, \eqref{eq:fisher-rouche-disk} also certifies the count. For $\beta_0=X+iY$, projecting onto the real $\beta$ axis before converting to temperature gives $1/X$, while converting first gives $\Real(1/\beta_0)=X/(X^2+Y^2)$. At $k=0$ and $G=0.001$ these are $0.27580949$ and $0.27580774$, respectively. Their difference at fixed $n$ is $O(G^2)$, the order of the peak displacement. Ref.~\cite{Xu:2026fch} compares projected singularities and response maxima in the supercritical regime. At fixed $J$ and real $\beta>0$, summing over quantized charges $Q=mq_{\rm unit}$ gives $\Xi_J(\beta,z)=\sum_m z^m Z_{J,mq_{\rm unit}}(\beta)$, with $z=\exp(\beta q_{\rm unit}\Phi)$. Electric Lee--Yang zeros~\cite{Yang:1952be,Lee:1952ig} at finite $z\ne0$ within the convergence domain arise from cancellation between charge sectors.

\section{Grand-canonical saddles and the near-extremal limit} \label{app:grandcanonical}
    At fixed angular and electric potentials, $J,Q$ can vary with temperature. We locate the saddles and compare the smooth branch's near-extremal entropy slope with the fixed-charge result~\eqref{eq:canonical-coefficient}.

\paragraph{The black-hole integral at fixed potentials.} \label{sec:contour}
    For real sources $\beta>0$, $|\Omega|<1$ and $\Phi$, we treat $J,Q$ as continuous. The Laplace transform of the black-hole density of states $\nu(E,J,Q)e^{S(E,J,Q)}$ gives
\begin{equation}
    \mathcal Z_{\BH}\simeq\int_{\BH}\dd E\,\dd J\,\dd Q\;
    \nu(E,J,Q)\exp\!\left[S-\beta(E-\Omega J-\Phi Q)\right].
    \label{eq:thermodynamic-laplace}
\end{equation}
    Electric boundary conditions distinguish the ensembles already for Reissner--Nordstr\"om--AdS~\cite{Louko:1996dw}. For uncharged Kerr--AdS$_5$, Ref.~\cite{Singhi:2025rfy} used a density-of-states integral at fixed angular potential. Both charges fluctuate in~\eqref{eq:thermodynamic-laplace}. In horizon variables $(r,a,q)$ the contour covers all real outer branches of Sec.~\ref{sec:minisuperspace},
\begin{equation}
    \cC_{\BH}:\quad r>0,\quad |a|<1,\quad -q_{\max}\le q\le q_{\max},
    \qquad \operatorname{or}(\cC_{\BH})=\dd r\wedge\dd a\wedge\dd q ,
    \label{eq:real-domain}
\end{equation}
    where $q_{\max}^2=r^2(1+a^2+3r^2)-a^2\ge0$. In the notation of~\eqref{eq:abbreviations}, $N=q_{\max}^2-q^2$ and $\Delta'_R(r)=N/r$. The radial polynomial is strictly convex, $\Delta_R''(R)=2+2a^2+12R^2>0$, so $N>0$ selects the outer horizon and $N=0$ its extremal boundary. For $a=q=0$ the radial derivative of the exponent tends to $-\beta/(2G)$ as $r\to0^+$. Thermal AdS requires a separate sector or an endpoint prescription. At fixed $J,Q$, the first law $\dd E=T_H\dd S$ relates the energy and entropy Jacobians,
\begin{align}
    \det\frac{\partial(S,J,Q)}{\partial(r,a,q)}
    &=\frac{\pi AD}{G^3r^2\Xi^5},\label{eq:jacobian}\\
    \det\frac{\partial(E,J,Q)}{\partial(r,a,q)}
    &=T_H\det\frac{\partial(S,J,Q)}{\partial(r,a,q)}
    =\frac{ND}{4G^3r^3\Xi^5}.
    \label{eq:energy-jacobian}
\end{align}
    A smooth, finite energy-space prefactor $\nu$ gives an entropy-space prefactor $\nu T_H$ vanishing at extremality. Conversely, summing the flat entropy integrals~\eqref{eq:canonical-entropy-integral} with weights $\omega(J,Q)$ gives $\nu=\omega(J,Q)/T_H$ in the interior. In either case,
\begin{align}
    \cZ_{\BH}&\simeq\int_{\cC_{\BH}}\dd r\,\dd a\,\dd q\;
    \mu(r,a,q)e^{\cI(r,a,q)},\label{eq:minisuperspace-integral}\\
    \cI&=-I_{\red}=S-\beta(E-\Omega J-\Phi Q),
    \qquad \mu=\nu\det\frac{\partial(E,J,Q)}{\partial(r,a,q)} .
    \label{eq:exponent}
\end{align}
    With $J=aE$ and $B=1-a\Omega$,
\begin{equation}
    I_{\red}(r,a,q;\beta,\Omega,\Phi)
    =\frac{\beta B[A(1+r^2)+q^2]}{2Gr\Xi^2}
    -\frac{\beta\Phi q}{G\Xi}-\frac{\pi A}{G\Xi}.
    \label{eq:full-action-before-limit}
\end{equation}
    The thermodynamic transform gives the action. An off-shell spacetime realization also specifies the horizon identification. Constrained rotating instantons allow the period and angular shift to differ from their smooth values~\cite{Wu:2026uys}.

\paragraph{Integration over electric charge.} \label{app:charge}
    At fixed $(r,a)$ and $B\ne0$, completing the square in $q$ gives
\begin{align}
    \cI&=\cI_{\mathrm{eff}}-\kappa(q-q_*)^2,\qquad
    \kappa=\frac{\beta B}{2Gr\Xi^2},\qquad q_*=\frac{\Phi r\Xi}{B},\nonumber\\
    \cI_{\mathrm{eff}}&=\frac{\pi A}{G\Xi}
    -\frac{\beta BA(1+r^2)}{2Gr\Xi^2}+\frac{\beta\Phi^2r}{2GB}.
\end{align}
    On the real contour $B>0$ implies $\kappa>0$, but $q_*$ may lie outside $[-q_{\max},q_{\max}]$. For a $q$-independent prefactor, integration over this interval multiplies $e^{\cI_{\rm eff}}$ by
\begin{equation}
    \frac{\sqrt\pi}{2\sqrt\kappa}
    \bigl[\operatorname{erf}(\sqrt\kappa\,(q_{\max}-q_*))
    +\operatorname{erf}(\sqrt\kappa\,(q_{\max}+q_*))\bigr] .
\end{equation}
    A $q$-dependent prefactor stays inside the integral. The centre $q_*$ solves only the charge equation. Interior saddles also require $\partial_r\cI=\partial_a\cI=0$.

\paragraph{Stationary black holes and their actions.}
    At fixed sources the first law gives
\begin{equation}
    \dd\cI=(1-\beta T_H)\dd S+\beta(\Omega-\Omega_H)\dd J
    +\beta(\Phi-\Phi_H)\dd Q .
\end{equation}
    In the real interior the entropy Jacobian~\eqref{eq:jacobian} is nonzero. Stationarity therefore sets all three coefficients independently to zero, matching the horizon temperature and potentials to the sources,
\begin{equation}
    \Omega=\frac{a(1+r^2)}A,\qquad
    \Phi=\frac{qr}A,\qquad \beta=\frac{4\pi rA}{N}.
    \label{eq:physical-saddle}
\end{equation}
    Substitution in~\eqref{eq:full-action-before-limit} recovers the smooth grand-canonical action~\cite{Caldarelli:1999xj},
\begin{equation}
    I_E^{\mathrm{on}}=\frac{\beta}{4Gr\Xi}
    \left[A(1-r^2)+\frac{q^2(a^2-r^2)}A\right].
    \label{eq:onshell}
\end{equation}
    The thermodynamic Jacobian can vanish under complex continuation. Working in $(r,a,q)$ retains candidates lost by dividing by it. For $D=(r^2+a^2)(1+r^2)+q^2$, the derivatives $F_i=\partial_i\cI$ are
\begin{align}
    F_r&=\frac{4\pi r^3\Xi-\beta BN}{2Gr^2\Xi^2},\label{eq:Fr}\\
    F_a&=\frac{1}{2Gr\Xi^3}\Bigl[4\pi ra(1+r^2)\Xi+\beta\Omega D\Xi
    -2\beta aB(1+r^2)\Xi\nonumber\\
    &\hspace{36mm}-4\beta aBD+4\beta\Phi qar\Xi\Bigr],\label{eq:Fa}\\
    F_q&=\frac{\beta(\Phi r\Xi-Bq)}{Gr\Xi^2}.\label{eq:Fq}
\end{align}
    With $\partial_r(D/r)=N/r^2$, the angular equation becomes
\begin{equation}
    F_a=\frac{a(1+r^2)}{r\Xi}F_r+\frac{2aq}{\Xi}F_q
    +\frac{\beta D}{2Gr^3\Xi^3}\,[\Omega A-a(1+r^2)].
    \label{eq:factor-identity}
\end{equation}
    For $\beta G r\Xi\ne0$, $F_i=0$ is therefore equivalent to
\begin{equation}
    Bq=\Phi r\Xi,\qquad \beta BN=4\pi r^3\Xi,\qquad
    D[\Omega A-a(1+r^2)]=0 .
    \label{eq:reduced-saddle-system}
\end{equation}
    The radial equation implies $B\ne0$. For $D\ne0$ the angular equation requires $A\ne0$, since $A=0$ would imply $r^2=-1$ and $\Xi=0$. Hence $B=r^2\Xi/A$ and the system reduces to~\eqref{eq:physical-saddle}. This branch contains the real contour ($D>0$). For complex solutions with $D=0$, $E=J=0$ and the angular equation in~\eqref{eq:reduced-saddle-system} holds identically. The remaining equations, measure and metric require separate checks.

\paragraph{Regular saddle branches.} \label{sec:roots}
    For $\Omega\ne0$, the angular and electric equations give
\begin{equation}
    a_\pm(r)=\frac{1+r^2\pm\sqrt{(1+r^2)^2-4\Omega^2r^2}}{2\Omega},
    \qquad q_\pm(r)=\frac{\Phi[r^2+a_\pm(r)^2]}r .
    \label{eq:angular-roots}
\end{equation}
    For real $r>0$ and $0<|\Omega|<1$, $a_-$ has the sign of $\Omega$ and satisfies $|a_-|<1$, while $|a_+|>1$. On either complex sheet, roots of $\beta N=4\pi rA$ must also satisfy~\eqref{eq:Fr}--\eqref{eq:Fq} in the regular chart $r\Xi D\ne0$. At $\Omega=0$ the angular equation gives $a=0$ on the real branch, leaving the Reissner--Nordstr\"om--AdS solutions
\begin{equation}
    r_\pm=\frac{2\pi\pm\sqrt{4\pi^2-3\beta^2(1-\Phi^2)}}{3\beta},
    \qquad q_\pm=\Phi r_\pm .
    \label{eq:RN-roots}
\end{equation}
    Here $r_\pm$ label solutions at the same boundary sources. Each positive real root gives an outer horizon. For real $\beta>0$ and $|\Phi|<1$, a positive discriminant gives two positive radii. They merge at $r=2\pi/(3\beta)$ when it vanishes and continue as a complex conjugate pair. For $|\Phi|\ge1$ only $r_+$ is positive. At $\Omega=0$ the complex angular equation also admits $r=\pm i$, which must be tested in~\eqref{eq:reduced-saddle-system} before dividing by $1+r^2$. For isolated nondegenerate saddles the oriented intersection of each upward manifold with the relative cycle fixes the corresponding coefficient. The cycle depends on the asymptotic ends and lateral prescription at a Stokes wall~\cite{Witten:2010cx}. App.~\ref{sec:numerical-prescription} treats $\arg G=0^+$. In scalar/axion wormhole models an integral transform relates the Dirichlet and Neumann partition functions even when the contributing saddles differ between ensembles~\cite{Hallsten:2026ptj}.

\paragraph{Near extremality at fixed potentials.} \label{sec:grandcanonical-comparison}
    Fix the potentials $(\Omega_0,\Phi_0)$ of a regular finite-area extremal black hole $z_0=(r_0,a_0,q_0)$ and approach $T=\beta^{-1}=0$ along the smooth nonextremal disk family~\cite{Carroll:2009maa}. The energy $W$ conjugate to $\beta$, its extremal value $W_0$ and the extremal entropy $S_0$ are
\begin{equation}
    W(z)=E(z)-\Omega_0J(z)-\Phi_0Q(z),\qquad
    W_0=\frac{r_0(a_0^2-r_0^4)}{G\Xi_0A_0},\qquad
    S_0=\frac{\pi A_0}{G\Xi_0}.
\end{equation}
    At $z_0$, $T_H=0$ and the horizon potentials match the sources, so the first law gives $\nabla W=0$. Set $K_{0ij}=\partial_i\partial_j W|_0$, $s_{0i}=\partial_i S|_0$ and $\delta z=z-z_0$. At fixed $G$ the off-shell expansion is
\begin{equation}
    I_{\red}=\beta W_0-S_0
    +\frac\beta2\delta z^{\mathsf T}K_0\delta z-s_0^{\mathsf T}\delta z
    +O(\delta z^2)+O(\beta\delta z^3).
    \label{eq:near-extremal-offshell}
\end{equation}
    For invertible $K_0$, $\nabla W=T\nabla S$ determines a local saddle branch through $z_0$ with $\delta z=O(T)$. Setting $\delta z=T\xi$ for bounded $\xi$ gives
\begin{align}
    I_{\red}&=\frac{W_0}{T}-S_0
    +T\left(\frac12\xi^{\mathsf T}K_0\xi-s_0^{\mathsf T}\xi\right)+O(T^2),
    \nonumber\\
    z_*(T)&=z_0+TK_0^{-1}s_0+O(T^2).
    \label{eq:scaled-near-extremal-action}
\end{align}
    Under complex continuation the transpose denotes a bilinear pairing. At the saddle,
\begin{equation}
    I_E^{\mathrm{on}}=\beta W_0-S_0-\frac{2\pi^2 C_{\Omega,\Phi}}\beta+O(\beta^{-2}),
    \qquad C_{\Omega,\Phi}=\frac{s_0^{\mathsf T}K_0^{-1}s_0}{4\pi^2}.
    \label{eq:gc-near-extremal-action}
\end{equation}
    The exponent has Hessian $-\beta K_0+O(1)$ there. If the saddle lies within a Gaussian width of extremality, the Gaussian approximation must retain the boundary $N=0$.

\paragraph{Entropy slope along the fixed-potential branch.} \label{app:entropy-slopes}
    Along this branch $\dd W=T_H\dd S$, so~\eqref{eq:gc-near-extremal-action} gives $S(T)=S_0+4\pi^2 C_{\Omega,\Phi}T+O(T^2)$. To recover the slope from horizon data, take $r$ as a local parameter at fixed $\Omega_H,\Phi_H$. For $r^2\ne a^2$, differentiating~\eqref{eq:physical-saddle} with respect to $r$ gives
\begin{equation}
    a'=\frac{2ra\Xi}{(1+r^2)(r^2-a^2)},\qquad
    q'=q\left(\frac{2r+2aa'}A-\frac1r\right).
\end{equation}
    At extremality ($N_0=0$),
\begin{align}
    S'_0&=\frac{2\pi r_0 A_0}{G\Xi_0(r_0^2-a_0^2)},\nonumber\\
    T'_{H,0}&=\frac{(r_0^4-a_0^2)[3r_0^4+3(1+a_0^2)r_0^2-a_0^2]}
    {2\pi r_0^2(1+r_0^2)(r_0^2-a_0^2)A_0}.
\end{align}
    For $T'_{H,0}\ne0$, their ratio fixes the slope,
\begin{equation}
    C_{\Omega,\Phi}=\frac{S'_0}{4\pi^2 T'_{H,0}}
    =\frac{r_0^3(1+r_0^2)A_0^2}
    {G\Xi_0(r_0^4-a_0^2)[3r_0^4+3(1+a_0^2)r_0^2-a_0^2]} .
    \label{eq:gc-explicit-coefficient}
\end{equation}
    For real $|\Omega_0|<1$, the angular equation implies $r_0^2>|a_0|\ge a_0^2$. Extremality then gives $\Phi_0^2-1=(r_0^4-a_0^2)(3r_0^2+a_0^2)/A_0^2>0$. On this branch $T'_{H,0}>0$ and $C_{\Omega,\Phi}>0$. For $X=(S,J,Q)$ and $P=(T_H,\Omega_H,\Phi_H)$, differentiating the first law at $z_0$ gives
\begin{equation}
    K_0=\left.\left(\frac{\partial X}{\partial z}\right)^{\mathsf T}
    \frac{\partial P}{\partial z}\right|_0,\qquad
    \left.\det\frac{\partial P}{\partial z}\right|_0
    =T'_{H,0}\left.(\partial_a\Omega_H)_{r,q}
    (\partial_q\Phi_H)_{r,a}\right|_0 .
\end{equation}
    By~\eqref{eq:jacobian} the Jacobian of $X$ is nonsingular. For $P$, the factors $T'_{H,0}$, $(\partial_a\Omega_H)_{r,q}=(1+r^2)(r^2-a^2)/A^2$ and $(\partial_q\Phi_H)_{r,a}=r/A$ are positive at $z_0$. Thus $K_0$ is invertible on this real branch, as assumed in~\eqref{eq:scaled-near-extremal-action}. Without rotation, $\Phi_0^2=1+3r_0^2$ and
\begin{equation}
    C_{\Phi}=\frac{r_0}{3G},\qquad
    I_E^{\mathrm{on}}=\beta(E_0-\Phi_0Q_0)-S_0
    -\frac{2\pi^2r_0}{3G\beta}+O(\beta^{-2}),
    \label{eq:RN-near-extremal-check}
    \end{equation}
    in agreement with the low-temperature expansion of the positive root of~\eqref{eq:RN-roots} at fixed $\Phi_0$.

\paragraph{Comparison with the fixed-charge ensemble.}
    The slopes differ because the saddle charges vary. Ref.~\cite{Poojary:2022vsz} considered a Kerr--AdS JT limit fixing a linear combination of energy and angular-momentum variations. Here we fix $p=(\Omega_0,\Phi_0)^{\mathsf T}$ and vary both components of $x=(J,Q)^{\mathsf T}$. Weighting each canonical sector~\eqref{eq:canonical-coefficient} by $e^{\beta p^{\mathsf T}x}$ gives its classical action
\begin{equation}
    I_{\mathrm{gc,IR}}(x)
    =\beta[E_0(x)-p^{\mathsf T}x]-S_0(x)
    -\frac{2\pi^2 C_{J,Q}(x)}{\beta}+O(\beta^{-2}).
    \label{eq:grandcanonical-throat-matching}
\end{equation}
    At the extremal charges $x_0$ the first law gives $\nabla_x E_0(x_0)=p$. Set $H=\partial_x^2 E_0|_{x_0}$ and $v=\nabla_x S_0|_{x_0}$. For invertible $H$, extremizing over $x$ gives $x_*-x_0=T H^{-1}v+O(T^2)$. The quadratic energy cost and linear change in extremal entropy contribute $-T v^{\mathsf T}H^{-1}v/2$ to the on-shell action. Comparing with~\eqref{eq:gc-near-extremal-action} gives
\begin{equation}
    C_{\Omega,\Phi}=C_{J,Q}(x_0)+\frac{1}{4\pi^2}v^{\mathsf T}H^{-1}v .
\end{equation}
    This classical saddle relation holds when the charge-sector measure enters only the prefactor. Without rotation, \eqref{eq:canonical-coefficient}~and~\eqref{eq:RN-near-extremal-check} give $C_{\Phi}-C_Q=r_0(1+3r_0^2)/[3G(1+6r_0^2)]>0$. Varying $Q$ thus increases the near-extremal entropy slope in this case.

\section{Thimble coefficients in the grand-canonical ensemble} \label{sec:numerical-prescription}
    At fixed potentials (App.~\ref{app:grandcanonical}), the black-hole contour $\cC_{\BH}$ in~\eqref{eq:real-domain} has a finite boundary at extremality. To cancel it, subtract a reference chain $\Gamma_{\partial}$ with the same oriented finite boundary and admissible asymptotic ends. The thimble of an isolated nondegenerate saddle $\sigma$ contributes if its upward manifold $\mathcal K_\sigma$ has nonzero intersection number $n_\sigma=\langle\cC_{\BH}-\Gamma_{\partial},\mathcal K_\sigma\rangle$. Deformations must preserve the prescribed ends and avoid singularities of the continued integrand $\mu e^{\cI}\,\dd r\wedge\dd a\wedge\dd q$.

\paragraph{Flow from a stationary point.} \label{sec:flows}
    Write $z=(r,a,q)=x+iy$ and $Y=(x,y)^{\mathsf T}$. All three variables flow, so trajectories can leave the conditional charge extremum $q_*(r,a)$ of App.~\ref{app:charge}. For $F=\partial_z\cI$ in~\eqref{eq:Fr}--\eqref{eq:Fq} and $\mathsf H=\partial_z F=U+iV$, the saddle equations and Jacobian take the real form
\begin{equation}
    \mathcal R(Y)=\begin{pmatrix}\Real F\\ \Imag F\end{pmatrix}=0,\qquad
    D_Y\mathcal R=\begin{pmatrix}U&-V\\ V&U\end{pmatrix}.
    \label{eq:numeric-saddles}
\end{equation}
    With weight $e^{\cI}$ and the flat Hermitian metric, the flows obey
\begin{equation}
    \dot z=\eta\,\overline{F(z)},\qquad
    \dot Y=b_\eta(Y)=\eta\begin{pmatrix}\Real F\\-\Imag F\end{pmatrix},
    \qquad
    \eta=
    \begin{cases}
        -1 &\text{on the descending thimble }\mathcal J_\sigma,\\
        +1 &\text{on the upward manifold }\mathcal K_\sigma .
    \end{cases}
    \label{eq:flows}
\end{equation}
    Dots denote derivatives with respect to flow time $s$. Holomorphy gives
\begin{equation}
    \frac{\dd\Real\cI}{\dd s}=\eta\sum_i|F_i|^2,
    \qquad \frac{\dd\Imag\cI}{\dd s}=0 .
    \label{eq:flow-checks}
\end{equation}
    Both flows preserve $\Imag\cI$. On nonconstant upward trajectories $\Real\cI$ increases strictly, so crossings away from $\sigma$ have the saddle's phase and greater height. The real Hessian $\mathsf L_\sigma$ of $\Real\cI$ at $Y_\sigma$ anticommutes with multiplication by $i$, pairing opposite eigenvalues. For nondegenerate $\sigma$ the positive and negative eigenspaces thus each have real dimension three. Their orthonormal frames $E_\pm$ obey
\begin{equation}
    \mathsf L_\sigma=
    \begin{pmatrix}U_\sigma&-V_\sigma\\-V_\sigma&-U_\sigma\end{pmatrix},
    \qquad \mathsf L_\sigma E_\pm=\pm E_\pm\Lambda_\pm,
    \label{eq:numeric-real-hessian}
\end{equation}
    where $\Lambda_\pm$ are positive diagonal matrices. A small sphere of radius $\epsilon$ about $Y_\sigma$ meets each local flow manifold in a two-sphere parametrized by $\omega(u^1,u^2)\in S^2$,
\begin{equation}
    Y_{\pm,0}(u)=Y_\sigma+\epsilon E_\pm\omega(u)+O(\epsilon^2).
    \label{eq:numeric-seeds}
\end{equation}
    Truncating at first order gives an initial error $O(\epsilon^2)$. The flows $b_\pm$ trace the respective manifolds outward.

\paragraph{Locating crossings with the physical contour.}
    Outside the initial sphere, the angles $u^1,u^2$ and flow time $s$ parametrize $\mathcal K_\sigma$. For the upward flow $\Psi_+$, real crossings satisfy
\begin{align}
    Y^\uparrow_\sigma(u,s)&=\Psi_+(s;Y_{+,0}(u)),\qquad s\geq0,
    \label{eq:numeric-upward-map}\\
    g_\sigma(u^1,u^2,s)&=\operatorname{pr}_yY^\uparrow_\sigma(u,s)=0 ,
    \label{eq:numeric-shooting}
\end{align}
    where $\operatorname{pr}_yY=(y_r,y_a,y_q)^{\mathsf T}$. Roots in the physical interior require $x_r>0$, $|x_a|<1$ and $N(x)>0$. We count each crossing once, even where angular charts overlap. For contacts at $N=0$ we use the boundary prescription defining $\Gamma_{\partial}$. For a deformed contour $Y_\cC(v)$ we solve $Y^\uparrow_\sigma(u,s)=Y_\cC(v)$ with three real parameters on each manifold. Inside the sphere we use the local upward manifold. For real sources a real saddle lies on the original contour. The lateral prescription $G=|G|e^{i\gamma}$, $\gamma\to0^+$ (App.~\ref{app:grandcanonical}), multiplies $\cI$ by $e^{-i\gamma}$ without moving the saddle. In an eigenbasis of the Hessian restricted to real variables at $\gamma=0$, the upward tangents acquire phases $\gamma/2$ for positive eigenvalues and $\gamma/2+\pi/2$ for negative ones, modulo $\pi$. The crossing is therefore transverse for small nonzero $\gamma$.

\paragraph{Intersection signs and Stokes jumps.}
    Orient the ambient space by $(x_r,x_a,x_q,y_r,y_a,y_q)$ and the real contour by $\dd r\wedge\dd a\wedge\dd q$. Fix the orientation of $E_+$ and orient the dual thimble so that $\langle\mathcal J_\sigma,\mathcal{K}_\sigma\rangle=+1$. With these orientations each isolated transverse crossing has sign $\operatorname{sgn}\det[\,T_\cC\ T_\mathcal K\,]$~\cite{Shoji:2025riv}. If $\langle\Gamma_{\partial},\mathcal K_\sigma\rangle=0$, then 
\begin{equation}
    n_\sigma=\langle\cC_{\BH},\mathcal K_\sigma\rangle
    =\sum_{p\in\cC_{\BH}\cap\mathcal K_\sigma}
    \operatorname{sgn}\det[\,T_\cC(p)\ T_\mathcal K(p)\,] .
    \label{eq:numeric-signed-count}
\end{equation}
    Otherwise subtract the signed count for $\Gamma_{\partial}$. Choose sphere coordinates with $\det[\partial_1\omega,\partial_2\omega,\omega]>0$ in the oriented $E_+$ frame. Since $\omega^{\mathsf T}\Lambda_+\omega>0$, the upward velocity has a positive outward component and $(u^1,u^2,s)$ orients $\mathcal K_\sigma$. On the real contour $T_\cC=(I_3,0)^{\mathsf T}$, so only the imaginary block of $T_\mathcal K$ enters the determinant. Outside the sphere this gives
\begin{equation}
    \varepsilon_p=\operatorname{sgn}\det D_{(u^1,u^2,s)}g_\sigma(p) .
    \label{eq:numeric-sign-real}
\end{equation}
    Transport the angular tangents $W_\alpha=\partial_\alpha Y^\uparrow_\sigma$ along the linearized upward flow,
\begin{equation}
    \begin{aligned}
        \dot W_\alpha&=\mathsf L(Y)W_\alpha, &
        W_\alpha(0)&=\partial_\alpha Y_{+,0},\qquad \alpha=1,2,\\
        \mathsf L(Y)&=\begin{pmatrix}U&-V\\-V&-U\end{pmatrix}, &
        T_\mathcal K&=[\,W_1\ W_2\ b_+(Y)\,] .
    \end{aligned}
    \label{eq:numeric-tangent-transport}
\end{equation}
    The lower three rows of $T_\mathcal K$ give $Dg_\sigma$. At a real saddle $T_\mathcal K=E_+$, so the local sign is $\operatorname{sgn}\det(\operatorname{pr}_yE_+)$. In a regular chart a zero determinant signals nontransversality. A global count requires all crossings, including those inside the sphere, and control of the $O(\epsilon^2)$ initial error and the ends at $r=0$, $\Xi=0$, infinity and the extremal boundary $N=0$. A descending connection between saddles of equal $\Imag\cI$ identifies a Stokes wall. The jump in each coefficient is the difference of the relative counts on the two sides, with the reference chain and orientations continued consistently. Sec.~\ref{sec:stokes} carries out the fixed-charge count.

\bibliographystyle{JHEP}
\bibliography{Refs}
\end{document}